%% file: main.tex
\documentclass[acmtog,nonacm,pbalance]{acmart}

\usepackage{multirow}
\usepackage{prettyref}
\usepackage{tikz}
\usetikzlibrary{arrows.meta,positioning,calc,shapes.geometric,decorations.pathreplacing,decorations.pathmorphing,fit,backgrounds}
\usepackage{subcaption}
\usepackage{bm,microtype}
\usepackage{graphicx}
\usepackage{amsmath}
\usepackage[ruled,linesnumbered]{algorithm2e}
\usepackage{caption}
\usepackage{hyperref}
\usepackage{comment}
\usepackage{xcolor}
\usepackage{colortbl}
\definecolor{rowgray}{gray}{0.85}%
\usepackage{wrapfig}
\usepackage{dblfloatfix}%

\renewcommand{\vec}[1]{\bm{#1}}
\newcommand{\mat}[1]{\bm{#1}}

\newcommand{\norm}[1]{\left\|{#1}\right\|}
\newcommand{\dev}{\operatorname{dev}}
\newcommand{\tr}{\operatorname{tr}}

\definecolor{myblue}{RGB}{31, 119, 180}
\definecolor{myorange}{RGB}{255, 127, 14}
\definecolor{mygreen}{RGB}{44, 160, 44}
\definecolor{myred}{RGB}{214, 39, 40}
\definecolor{myviolet}{RGB}{148, 103, 189}
\definecolor{mygray}{RGB}{127, 127, 127}
\definecolor{algcomment}{RGB}{70, 140, 210}

\SetCommentSty{algcommentfont}
\SetKwComment{tcp}{\textcolor{algcomment}{// }}{}

\tikzset{
  block/.style={draw, rounded corners=2pt, align=center, font=\small, inner sep=4pt, minimum height=1.6em},
  solver/.style={block, thick},
  arrow/.style={-{Latex[length=2mm]}, thick},
  darrow/.style={{Latex[length=2mm]}-{Latex[length=2mm]}, thick},
  lbl/.style={font=\footnotesize, align=center},
}

\AtBeginDocument{%
  }

\setcopyright{none}
\begin{document}

\title{Realistic Composite Fabrics}

\author{Zixuan Lu}
\orcid{0000-0003-0067-0242}
\affiliation{%
  \institution{University of Utah}
  \city{Salt Lake City}
  \country{USA}}
\email{birdpeople1984@gmail.com}

\author{Zhiyong He}
\affiliation{%
  \institution{University of Utah}
  \city{Salt Lake City}
  \country{USA}}
\email{minuaglly@gmail.com}

\author{Dewen Guo}
\affiliation{%
  \institution{University of Utah}
  \city{Salt Lake City}
  \country{USA}}
\email{guodw.sh@gmail.com}

\author{Xiang Feng}
\affiliation{%
  \institution{University of California, Los Angeles}
  \city{Los Angeles}
  \country{USA}}
\email{xfeng.cg@gmail.com}

\author{Chun Yuan}
\affiliation{%
  \institution{University of Utah}
  \city{Salt Lake City}
  \country{USA}}
\email{yuanchunisme@gmail.com}

\author{Yanjia Huang}
\orcid{0009-0009-1092-3275}
\affiliation{%
  \institution{Envora, Inc.}
  \city{Los Angeles}
  \country{USA}}
\email{sam.yjhuang@gmail.com}

\author{Huamin Wang}
\affiliation{%
  \institution{Style3D}
  \city{Zhejiang}
  \country{China}}
\email{wanghmin@gmail.com}

\author{Chenfanfu Jiang}
\affiliation{%
  \institution{University of California, Los Angeles}
  \city{Los Angeles}
  \country{USA}}
\email{chenfanfu.Jiang@gmail.com}

\author{Yin Yang}
\affiliation{%
  \institution{University of Utah}
  \city{Salt Lake City}
  \country{USA}}
\email{yin.yang@utah.edu}

\begin{abstract}
Quilts, pillows and down coats are composite fabrics, i.e., shells of fabric sewn into chambers, each holding a loose and highly compressible filler. Their look comes from both materials at once, since a pressurized shell alone slumps like a balloon and a filler alone pulls apart into wisps. Simulating them realistically therefore requires resolving a thin fabric with robust contact and a bulk filler under large plastic deformation, two regimes that are best served by different solvers. We propose a framework for realistic composite fabrics that couples an implicit shell solver with augmented Lagrangian contact and an implicit material point method (MPM) for the filler. The core of our method is a consensus alternating direction method of multipliers (ADMM). Every filler particle near the fabric receives a copy of its end-of-step position, which the shell solver treats as a thick contact point and the MPM Lite step pulls its particle toward with a quadratic target. Both solvers thus stay implicit, the whole filler acts on the fabric within one frame, and the momentum exchanged at the interface is conserved by construction. Since a composite fabric has no obvious start state, we further propose a sag-free initialization from the flat sewing pattern and a target pressure. A forward problem inflates the shell alone to its target shape, and an inverse problem solves for the rest state of the filler such that this shape is a static equilibrium of the coupled system, which turns the sewing pattern into a simulation-ready asset. We complete the framework with a fiber filler model featuring van Wyk compaction, cap plasticity and slow re-loft. We demonstrate our method on quilts, pillows, down coats and a dressed bed.
\end{abstract}



\begin{teaserfigure}
\centering
\includegraphics[width=\textwidth]{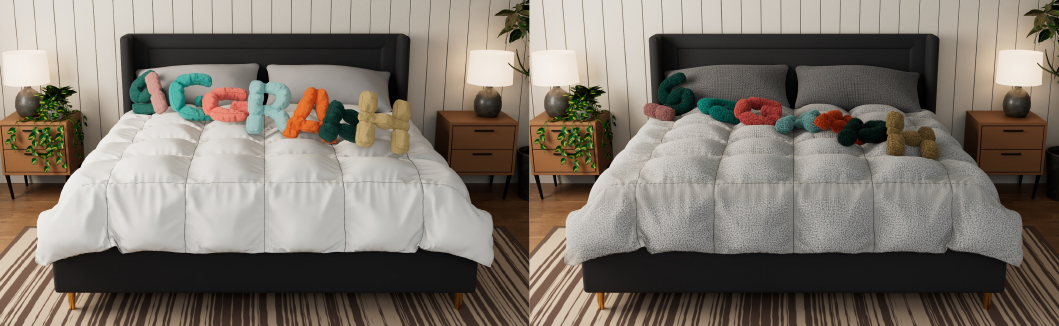}
\captionof{figure}{\textbf{Dressing the bed.}~~A dressed bed with a king-size quilt of $6\times6$ chambers, two pillows and the eight SIGGRAPH letter pillows. Each of them is a shell of fabric sewn into chambers that hold a loose filler, and each starts from its flat sewing pattern, which our sag-free initialization turns into a start state in static equilibrium. Our coupling then simulates the fabric and the filler of all garments together on one filler grid. Left, the letters fall in a row onto the quilt. Right, the scene at rest seen through the fabric, with every garment drawn as a wireframe and its filler as particles.}
\label{fig:teaser}
\Description{}
\end{teaserfigure}

\maketitle
\input{intro}
\input{related}
\input{background}
\input{formulation}
\input{filler}
\input{admm}
\input{initialization}
\input{implementation}
\input{experiments}
\input{conclusion}

\clearpage\clearpage%
\bibliographystyle{ACM-Reference-Format}
\bibliography{ref}
\input{appendix}
\end{document}

%% file: intro.tex
\section{Introduction}\label{sec:intro}
Quilts, pillows and down coats are everywhere in daily life, and they are increasingly common in digital content, from a comforter on a virtual bed to a puffer jacket on a walking character. Each of them is a shell of fabric sewn into chambers, and each chamber holds a loose filler of down clusters or fiber batting. We call such a shell with its filler a composite fabric. The two materials could hardly be more different. The fabric is thin and nearly inextensible, it gathers along the seams, and it carries the pressure of the filler as a membrane carries gas. The filler is a bulk and highly compressible solid whose stiffness is measured in pascals and whose density is close to that of air. Neither material alone looks right. A pressurized membrane slumps like a balloon, and a filler without a shell pulls apart into wisps. A realistic composite fabric thus needs both materials and their interplay, yet despite their ubiquity, composite fabrics have received little attention as a simulation problem.

The two materials call for two different solvers. Thin shells with contact are well served by implicit finite elements with penetration-free contact~\cite{li2021codimensional,zheng2025barrierfree}, while loose and plastic matter is the home ground of the material point method (MPM)~\cite{stomakhin2013snow,jiang2016course}. The difficulty lies in coupling them. The two meet only through contact at the fabric, the contact is the stiffest part of the system, and the force the fabric must carry is the response of the whole filler rather than of the particles that touch it. A resting quilt holds the weight of all its filling, and a pressed pillow pushes back with the stiffness of all of it. Recent couplings of finite elements and MPM resolve the interface with barrier contact~\cite{li2022bfemp}, or integrate the contact implicitly with the finite element step while the MPM body advances with explicit substeps~\cite{li2024dynamicduo}. In a composite fabric, however, we find that the interior of the filler must take part in the implicit solve for the fabric to hold resting loads and impacts at practical frame sizes (\autoref{sec:bound}).

We propose a framework for realistic composite fabrics whose core is a coupling in which both solvers stay implicit and agree on the interface. Concretely, every particle near the fabric receives a copy of its end-of-step position. The shell solver treats the copies as thick contact points inside its barrier-free augmented Lagrangian contact solve~\cite{zheng2025barrierfree}, and the filler solver, an implicit MPM step in the MPM Lite formulation~\cite{feng2026mpmlite}, pulls each particle toward its copy with a quadratic target term. A multiplier per copy closes the exchange. The resulting consensus alternating direction method of multipliers (ADMM)~\cite{boyd2011admm} lets the whole filler act on the fabric within one frame and reuses both solvers almost unchanged, and one final filler solve under the contact force of the shell makes the momentum exchange at the interface exact. To make the iteration converge in practice, we lag friction once per frame, weight each copy by the effective masses at its contact, and admit contact pairs by proximity. The filler runs on an adaptive grid whose tiles follow the material without a bounding box.

A composite fabric also poses a problem before the first time step. Its rest shape is the flat sewing pattern, but the simulation must start from the puffed state in which fabric, seams and bending balance the pressure of the filler, and that state depends on how much filler each chamber holds. Seeding the filler at its rest loft inside a guessed shape makes the garment deflate or swell as soon as the simulation begins, much as an elastic body sags when its given shape is taken as its rest shape~\cite{twigg2011sagfree,hsu2022sagfree}. We therefore pose the initialization as a forward problem followed by an inverse problem. The forward problem replaces the filler by a target pressure and solves the static equilibrium of the shell alone, which gives the target shape with its gathered seams. The inverse problem then solves for the rest state of the filler, i.e., the deformation gradient and reference volume of every particle, such that the filler at rest exerts that pressure on the shell and the target shape is a static equilibrium of the coupled system. The continuum inverse problem has a closed-form solution, and the defect of its discretization reduces to one scalar unknown per chamber, so the amount of filler becomes a result rather than an input.

Finally, down and batting compact under load, show hysteresis and recover their loft slowly, which common MPM materials do not capture. We model them with a hyperelastic form of van Wyk's law for fibrous assemblies~\cite{vanwyk1946}, a cap plasticity and an air clock, in the invertible form that MPM Lite requires.

In summary, this paper makes three contributions.
\begin{itemize}
  \item A consensus ADMM coupling of an implicit shell solver with barrier-free contact and an implicit MPM, which keeps both solvers implicit and conserves the momentum exchanged at the interface, running on an adaptive MPM grid without domain boundaries.
  \item A fiber filler model with compaction, hysteresis and slow re-loft for MPM Lite.
  \item A sag-free initialization of composite fabrics from their sewing patterns, posed as a forward problem for the target shape of the shell and an inverse problem for the rest state of the filler.
\end{itemize}
We demonstrate our method on quilts, pillows, down coats and a dressed bed. The code and data of our pipeline will be released.

%% file: related.tex
\section{Related Work}\label{sec:related}
Filled garments touch several well-studied problems, namely cloth simulation and contact, the material point method, the coupling of solvers, and the initialization of a simulation from a design. We briefly review the studies that are most relevant to our work.

\paragraph{Cloth simulation and contact}
Cloth has been simulated with mass-spring networks and finite elements, and implicit integration~\cite{baraff_large_1998} made large time steps practical. Bending is commonly modeled on hinges between adjacent triangles~\cite{bridson_simulation_2005,grinspun_discrete_2003}, and adaptive remeshing resolves wrinkles where they form~\cite{narain2012adaptive}. Casting the implicit step as the minimization of an incremental potential~\cite{martin_unified_2010,gast_optimization_2015} opened the door to optimization-based solvers such as projective dynamics~\cite{bouaziz_projective_2014}, its ADMM generalization~\cite{overby2017admmpd} and its parallel variants on the GPU~\cite{lan2022pdipc,guo2026multilevel} and the multicore CPU~\cite{lu2025cpucloth}, while vertex block descent~\cite{chen2024vbd} replaces the global solve by local vertex updates. Garments are designed as sewing patterns, which have been draped and edited interactively~\cite{umetani2011couture} and parsed into three-dimensional garments~\cite{berthouzoz2013parsing}, and outfits of several garments have been assembled progressively and transferred to new poses~\cite{guo2025outfit}. Robust contact has long been central to all of these solvers. Bridson et al.~\shortcite{bridson2002robust} combined repulsions with impact zones, Harmon et al.~\shortcite{harmon2008robust} resolved simultaneous collisions, I-Cloth~\cite{tang2018icloth} brought incremental collision handling to the GPU, and frictional contact has been solved implicitly for adaptive cloth~\cite{li2018implicitfriction} and within projective dynamics~\cite{ly2020pdfriction}. Incremental potential contact (IPC)~\cite{li2020ipc,li2021codimensional} guarantees intersection-free trajectories with a logarithmic barrier and continuous collision detection, and later work accelerated it on the GPU~\cite{lan2023stencil,huang2024gipc}, improved its conditioning with a barrier-augmented Lagrangian that admits an inexact Newton solve with PCG~\cite{guo2024bal}, and replaced the barrier by a cubic energy with adaptive stiffness~\cite{ando2024cubic}. A barrier, however, is ill-conditioned close to contact. Zheng et al.~\shortcite{zheng2025barrierfree} remove it, enforcing the linearized constraints with an augmented Lagrangian and advancing an intersection-free state along a path certified by continuous collision detection. We build on this method because its multipliers are the contact forces, which a momentum-conserving coupling needs, and because its contact points can be arbitrary thick points, which lets the filler particles enter the garment solve.

\paragraph{Material point method}
MPM~\cite{sulsky1995mpm,jiang2016course} tracks the material with particles and solves the momentum on a background grid, which makes large deformation and topological change routine. In graphics, it has simulated snow~\cite{stomakhin2013snow}, sand~\cite{klar2016drucker} and viscoelastic and elastoplastic solids~\cite{fang2019sillyrubber} with APIC~\cite{jiang2015apic} and MLS-MPM~\cite{hu2018mlsmpm} transfers. Implicit integration~\cite{gast_optimization_2015,wang2020hot} allows large time steps, GPU implementations~\cite{gao2018gpumpm,wang2020multigpu} scale MPM to millions of particles, and adaptive grids concentrate the resolution where the material is~\cite{gao2017adaptive,wang2025cirrus}. Since the particles serve as quadrature points, the cost of an implicit MPM step grows with the number of particles per cell. MPM Lite~\cite{feng2026mpmlite} removes this dependence by integrating at the cell centers with linear kernels and transferring the stress instead of the deformation gradient. Its particle end positions are linear in the grid velocities, and its step can be solved again at the cost of one grid solve, two properties our coupling exploits. We extend it to an adaptive grid with hanging-node constraints whose tiles follow the material without a bounding box. Cloth has also been simulated inside MPM, as an anisotropic continuum~\cite{jiang2017anisotropic}, as Lagrangian shells whose contact is resolved on the grid~\cite{guo2018thinshell}, and in hybrid frameworks~\cite{han2019hybrid}. These methods share one velocity field among the materials and resolve the contact of the cloth at the resolution of the grid, whereas a filled garment needs millimeter-scale seams and self-contact on a grid coarse enough for a whole quilt. We therefore keep the fabric in its own solver.

\paragraph{Coupling of solvers}
Coupling two solvers through an interface is a classic problem in graphics. Batty et al.~\shortcite{batty2007variational} solved the interface between rigid solids and fluids together with the pressure in a variational framework, Robinson-Mosher et al.~\shortcite{robinsonmosher2008twoway} extended the two-way coupling to deformable solids and thin shells, and cut-cell methods keep the coupled system positive definite~\cite{zarifi2017cutcell}. Liquids and fabrics have been coupled across scales~\cite{fei2018liquidfabric}, discrete and continuum granular media through an adaptive hybrid~\cite{yue2018hybridgrains}, and all materials as particles in a unified solver~\cite{macklin2014unified}. IQ-MPM~\cite{fang2020iqmpm} couples an MPM solid and a fluid monolithically on the grid. For finite elements and MPM, BFEMP~\cite{li2022bfemp} prevents interpenetration with barrier contact, and the dynamic duo~\cite{li2024dynamicduo} integrates the contact implicitly with the finite element step while the MPM body advances with explicit substeps. We compare our method with the latter in \autoref{sec:bound}. Partitioned methods~\cite{akbay2018partitioned} instead iterate the interface exchange until the two solvers agree, which is the spirit of our method. We cast this iteration as an alternating direction method of multipliers (ADMM)~\cite{boyd2011admm}, which splits a problem into subproblems that share their variables through consensus constraints. In graphics, ADMM generalizes projective dynamics to hyperelastic materials and hard constraints~\cite{narain2016admm,overby2017admmpd}, Anderson acceleration speeds up such iterations~\cite{peng2018anderson}, and domain decomposition couples the subdomains of one mesh through dual variables at their interfaces~\cite{lu2025cpucloth}. Our method splits along the materials instead. The shell and the filler are the two subproblems, the consensus constraint ties the copies of the interface particles to the particles themselves, and the momentum exchange is exact at commit.

\paragraph{Sag-free initialization and inverse problems}
A deformable object whose given shape is taken as its rest shape sags as soon as the simulation begins. Sag-free initialization treats the given shape as a static equilibrium under gravity and solves the inverse problem for the rest state. For hair, the rest configuration of a single strand has been computed by inverse dynamics~\cite{hadap2006strands} and inverse statics~\cite{derouet2010inverse}, and that of a full hairstyle under frictional contact~\cite{derouet2013inverse}. Twigg and Ka\v{c}i\'c-Alesi\'c~\shortcite{twigg2011sagfree} optimized the rest state of mass-spring systems. The related inverse elastic shape design finds a rest shape that deforms to a desired shape under gravity by a global nonlinear solve~\cite{chen2014anm}, also for shells with contact and friction~\cite{ly2018inverse}. Hsu et al.~\shortcite{hsu2022sagfree} avoid the global nonlinear solve with two stages, a global linear solve for the internal forces of the static equilibrium and local solves for the rest state of each element. This gave the first sag-free initialization of the material point method, with a deformation gradient solved per particle, and was extended to hybrid strand and grid hair with inequality constraints that keep the stress inside the yield surface~\cite{hsu2023sagfreehair}. Our setting differs in three ways. First, the shape at the start of the simulation is not given. Only the sewing pattern and a target pressure are, so a forward problem must produce the shape first. Second, the unknown is the rest state of a filler that a shell encloses and that acts on it through contact only, and this rest state decides how much filler the garment holds. Third, the filler is elastoplastic, so its rest state must be a fixed point of the return map, a case the general method leaves open.

\paragraph{Inflated and fibrous structures}
Inflatables have been designed as pressurized membranes~\cite{skouras2014inflatables,panetta2021inflatables}, and a sheet inflated at negligible strain takes the taut shape of the mylar balloon~\cite{paulsen1994mylar}. Our forward problem is such an inflation, with the sewing pattern as rest shape and the seams gathered. A filled garment differs in that the pressure comes from a solid filler whose mass and stiffness matter, which is what the inverse problem accounts for. Tension-field theory~\cite{pipkin1986relaxed,steigmann1990tension} gives the relaxed energy of a membrane that wrinkles instead of carrying compression, used in graphics for fine wrinkles on coarse meshes~\cite{chen2021wrinkling}. Van Wyk~\shortcite{vanwyk1946} described the compression of fiber assemblies as the bending of fiber segments between contacts, and Carnaby and Pan~\shortcite{carnaby1989hysteresis} explained its hysteresis by frictional slip. Our filler is a hyperelastic and elastoplastic form of these two laws.

%% file: background.tex
\section{Background}\label{sec:background}
A filled garment is made of two materials of very different nature. The fabric is a thin and nearly inextensible surface whose seams and contacts must be resolved precisely, so we discretize it as a triangle mesh. The filler is a loose bulk that compacts and flows plastically, under which a mesh would tangle, so we represent it with particles and simulate it with the material point method (MPM). This section first casts one time step of the two systems as a single optimization, and then reviews the contact solver of the garment and the MPM solver of the filler on which our coupling is built.

\subsection{The coupled step as an optimization}\label{sec:bg_coupled}
With implicit Euler time integration, the garment step solves a variational optimization~\cite{gast_optimization_2015},
\begin{equation}\label{eq:EA}
  \min_{\vec{x}}\; E_A(\vec{x}) = \tfrac12\,\norm{\vec{x}-\tilde{\vec{x}}}^2_{\mat{M}} + h^2\,E(\vec{x}).
\end{equation}
Here, $\vec{x}\in\mathbb{R}^{3n}$ is the unknown, i.e., the end-of-step positions of all $n$ garment vertices, and $\tilde{\vec{x}} = \vec{x}^t + h\vec{v}^t + h^2\mat{M}^{-1}\vec{f}_{\text{ext}}$ is a known vector that depends on the previous position $\vec{x}^t$, the velocity $\vec{v}^t$ and the external force $\vec{f}_{\text{ext}}$. $\mat{M}$ is the mass matrix and $h$ the time step size. The first term is the inertia potential, which penalizes accelerated movement, and $E$ is the elastic energy of the garment (\autoref{sec:shell}).

MPM solves the momentum of the filler on a background grid rather than at the particles. Its unknown is therefore not a position but the vector $\vec{v}\in\mathbb{R}^{3n_g}$ of velocities at the $n_g$ active grid nodes. In the same units as Eq.~\eqref{eq:EA}, the MPM step minimizes
\begin{equation}\label{eq:EB}
  E_B(\vec{v}) = h^2\Big[\tfrac12\,\norm{\vec{v}-\vec{v}^*}^2_{\mat{M}_g} + \sum_c V_c\,\Psi\big(\mat{F}_c(\vec{v})\big)\Big],
\end{equation}
where $\mat{M}_g$ is the lumped grid mass and $\vec{v}^*$ the grid velocity after the external force. The second term is the elastic potential of the filler, with $V_c$, $\mat{F}_c(\vec{v})$ and $\Psi$ the volume, the trial deformation gradient and the energy density at cell $c$ (\autoref{sec:bg_mpm}). A particle $p$ moves with the velocity interpolated from the grid, so it ends the step at
\begin{equation}\label{eq:xp}
  \vec{x}_p(\vec{v}) = \vec{x}^n_p + h\textstyle\sum_i w_{ip}\,\vec{v}_i =: \vec{x}^n_p + (\mat{P}\vec{v})_p,
\end{equation}
where $\vec{x}^n_p$ is its start position and $w_{ip}$ the weight of node $i$ at the particle. The matrix $\mat{P}$ gathers the displacements of all particles, so the particle end positions are linear in $\vec{v}$.

On their own, Eq.~\eqref{eq:EA} and Eq.~\eqref{eq:EB} are two independent problems. The garment and the filler interact only through contact at the fabric, which we denote by $C$, evaluated between the garment vertices and the particle end positions. This interface is where the two systems exchange momentum. The filler pushes the fabric outward, the fabric holds the filler in, and the contact forces on the two sides must be equal and opposite. The coupled step then reads
\begin{equation}\label{eq:coupled}
  \min_{\vec{x},\vec{v}}\; \underbrace{E_A(\vec{x})\vphantom{\big(}}_{\text{garment}} + \underbrace{E_B(\vec{v})\vphantom{\big(}}_{\text{filler}} + \underbrace{C\big(\vec{x},\, \vec{x}_p(\vec{v})\big)}_{\text{garment--filler contact}}.
\end{equation}
A monolithic Newton solve of Eq.~\eqref{eq:coupled} needs one linear system over both the mesh and the grid. We instead keep the two solvers and alternate between them (\autoref{sec:admm}). The rest of this section reviews each solver.

\subsection{Collision handling of the garment system}\label{sec:bg_al}
Eq.~\eqref{eq:EA} does not account for contact, which is pervasive in our setting. The layers of the garment fold onto each other, and the colliders press on it from outside. With contact, the garment step becomes a constrained optimization,
\begin{equation}\label{eq:garmentcon}
  \min_{\vec{x}}\; E_A(\vec{x}) \quad\text{s.t.}\quad d_i(\vec{x}) \ge \delta, \quad i\in\mathcal{C}.
\end{equation}
Here, $\mathcal{C}$ is the active set of vertex--face and edge--edge pairs, $d_i$ is the unsigned distance of pair $i$ and $\delta$ a small contact offset. IPC~\cite{li2020ipc} turns Eq.~\eqref{eq:garmentcon} into an unconstrained problem by adding a logarithmic barrier to the objective. The barrier, however, becomes extremely stiff as $d_i$ approaches zero, which deteriorates the conditioning and slows down the linear solver. Zheng et al.~\shortcite{zheng2025barrierfree} instead keep the constraints and enforce them with an augmented Lagrangian, and we adopt their method.

Concretely, the method maintains an intersection-free state $\vec{x}$ and an intermediate state $\hat{\vec{x}}$, which is allowed to penetrate. Each constraint is linearized at the intersection-free state,
\begin{equation}\label{eq:lincon}
  c_i(\hat{\vec{x}}) = d_i(\vec{x}) - \delta + \nabla d_i(\vec{x})^\top(\hat{\vec{x}}-\vec{x}) \ge 0 ,
\end{equation}
and $\hat{\vec{x}}$ minimizes the augmented Lagrangian
\begin{equation}\label{eq:phr}
  \mathcal{L}_A(\hat{\vec{x}}) = E_A(\hat{\vec{x}}) + \sum_{i\in\mathcal{C}} \tfrac{\kappa}{2}\big(\max(0,\, \lambda_i/\kappa - c_i(\hat{\vec{x}}))\big)^2 ,
\end{equation}
where $\lambda_i\ge0$ is the Lagrange multiplier of pair $i$ and $\kappa$ the penalty stiffness. After each solve, the multipliers are updated by $\lambda_i\leftarrow\max(0,\lambda_i-\kappa\,c_i(\hat{\vec{x}}))$, and $\vec{x}$ advances toward $\hat{\vec{x}}$ as far as continuous collision detection (CCD) allows, i.e., $\vec{x}\leftarrow(1-\alpha)\,\vec{x}+\alpha\,\hat{\vec{x}}$ with the largest intersection-free $\alpha\in[0,1]$. The pairs that block the advance join $\mathcal{C}$, and the iteration repeats until $\vec{x}$ has essentially caught up with $\hat{\vec{x}}$. Intuitively, $\hat{\vec{x}}$ explores the contact configuration freely, while $\vec{x}$ follows it along a path certified by CCD, so the returned state is always free of penetration. Friction follows the lagged model of IPC, with the normal forces taken from the multipliers of the previous step.

Two features of this solver are essential to our coupling. First, $\lambda_i/h^2$ is the contact force of pair $i$, so the solver returns the force exchanged through contact in addition to the positions. Second, Eq.~\eqref{eq:lincon} only requires a distance and its gradient, so a thick point with a mass, e.g., a filler particle, can enter the solve as an extra vertex without elasticity.

With its contact handled, the garment step minimizes $\mathcal{L}_A$. Replacing the garment term of Eq.~\eqref{eq:coupled} accordingly, the coupled step with the contact of the garment reads
\begin{equation}\label{eq:coupledcon}
  \min_{\vec{x},\vec{v}}\; \mathcal{L}_A(\vec{x}) + E_B(\vec{v}) + C\big(\vec{x},\, \vec{x}_p(\vec{v})\big).
\end{equation}

\subsection{Implicit MPM and MPM Lite}\label{sec:bg_mpm}
MPM~\cite{sulsky1995mpm,jiang2016course} tracks the material with particles, which carry the mass, the volume $V_p$, the velocity, the deformation gradient $\mat{F}_p$ and the plastic history, and it uses a background grid to solve the momentum. Each step transfers the mass and momentum of the particles to the grid, solves for the new grid velocities, and interpolates them back to the particles, which then advect and update their deformation gradient as
\begin{equation}\label{eq:Fupdate}
  \mat{F}_p \leftarrow \mathcal{Z}\big((\mat{I}+h\,\nabla\vec{v}_p)\,\mat{F}_p\big),
\end{equation}
where $\nabla\vec{v}_p$ is the velocity gradient interpolated at the particle and $\mathcal{Z}$ the plastic return mapping. Because the grid is reset every step, MPM handles large deformation and topological change naturally, which makes it a good fit for the filler.

In implicit MPM~\cite{gast_optimization_2015}, the grid velocities minimize Eq.~\eqref{eq:EB}, with the elastic potential integrated at the particles, i.e., $\sum_p V_p\,\Psi(\mat{F}_p(\vec{v}))$. This is expensive. Every evaluation of the gradient or of a Hessian-vector product loops from the grid to all particles and back, and the quadratic B-spline kernels widen the stencil further, so the cost of the solve grows with the number of particles per cell.

MPM Lite~\cite{feng2026mpmlite} removes the particles from the implicit solve. First, it views the grid as a hexahedral finite element mesh with a single quadrature point at each cell center, and transfers the particle data to the cells with compact trilinear weights $w_{cp}$. Second, since an average of deformation gradients has no physical meaning, it transfers the Kirchhoff stress $\bm{\tau}_p$ instead,
\begin{equation}\label{eq:unload}
  V_c = \textstyle\sum_p w_{cp}\,V_p, \qquad \bm{\tau}_c = \tfrac{1}{V_c}\textstyle\sum_p w_{cp}\,V_p\,\bm{\tau}_p ,
\end{equation}
which preserves the total stress, $\sum_c V_c\bm{\tau}_c = \sum_p V_p\bm{\tau}_p$. Then, because the energy of an isotropic material depends only on the stretch, a rotation-free stretch $\mat{S}_c$ is recovered by inverting the stress law, $\mat{P}(\mat{S}_c)\,\mat{S}_c^\top = \bm{\tau}_c$ with $\mat{P}=\partial\Psi/\partial\mat{F}$, and the trial deformation gradient of Eq.~\eqref{eq:EB} becomes
\begin{equation}\label{eq:trial}
  \mat{F}_c(\vec{v}) = \big(\mat{I} + h\,\mat{G}_c(\vec{v})\big)\,\mat{S}_c ,
\end{equation}
with $\mat{G}_c(\vec{v})$ the velocity gradient at the cell center. In other words, the cells carry everything the solve needs, and Eq.~\eqref{eq:EB} becomes a standard finite element problem on the grid whose cost does not depend on the number of particles.

Two properties of MPM Lite make it suitable for our coupling. Since all transfer weights are fixed within a step, the end position of Eq.~\eqref{eq:xp} is linear in $\vec{v}$, with $w_{ip}=\sum_c w_{cp}\,w_{ic}$ and $w_{ic}=1/8$ the weight from a cell center to its corner nodes. And since the transfers do not depend on the solution, Eq.~\eqref{eq:EB} can be solved again from the same start state with an extra term in the objective, which our alternation does in every sweep.

%% file: formulation.tex
\section{Modeling Filled Garments}\label{sec:formulation}
\autoref{sec:background} leaves two parts of the coupled step open, namely the elastic energy $E$ of the garment and the energy density $\Psi$ of the filler. In this section, we specify both.

\subsection{The garment}\label{sec:shell}
As is common in cloth simulation~\cite{baraff_large_1998,grinspun_discrete_2003}, the elastic energy of the garment consists of a membrane energy $E_m$ and a bending energy $E_b$. A filled garment is in addition sewn together, which we model with a stitch energy $E_s$ and a gather energy $E_g$,
\begin{equation}\label{eq:shellU}
  E(\vec{x}) = E_m(\vec{x}) + E_b(\vec{x}) + E_s(\vec{x}) + E_g(\vec{x}).
\end{equation}

\paragraph{Membrane and bending}
We use the St.~Venant--Kirchhoff (StVK) membrane energy and the discrete shell bending energy of Grinspun et al.~\shortcite{grinspun_discrete_2003},
\begin{equation}\label{eq:membrane}
\begin{aligned}
  E_m(\vec{x}) &= \sum_{t} A_t\Big(\mu_m\norm{\mat{G}_t}_F^2 + \tfrac{\lambda_m}{2}\big(\tr\mat{G}_t\big)^2\Big),\\
  E_b(\vec{x}) &= \sum_{e} k_b\,\frac{3\,\bar{\ell}_e^2}{\bar{A}_e}\,\big(\theta_e - \bar{\theta}_e\big)^2 .
\end{aligned}
\end{equation}
Here, $t$ runs over the triangles, $A_t$ is the rest area of triangle $t$, $\mat{F}_t\in\mathbb{R}^{3\times2}$ its deformation gradient from the flat sewing pattern, and $\mat{G}_t = \tfrac12(\mat{F}_t^\top\mat{F}_t - \mat{I})$ its Green strain. The parameters $\mu_m$ and $\lambda_m = 2\mu_m\nu/(1-\nu)$ are the Lam\'e parameters of the membrane per unit area, with the Poisson ratio $\nu$. The edge $e$ runs over the edges shared by two triangles, $\theta_e$ and $\bar{\theta}_e$ are its current and rest dihedral angles, $\bar{\ell}_e$ its rest length and $\bar{A}_e$ the total rest area of its two triangles. The membrane stiffness $\mu_m$, the Poisson ratio $\nu$ and the bending stiffness $k_b$ are the material parameters of the fabric. Intuitively, $E_m$ penalizes the stretch and shear of each triangle, and $E_b$ penalizes the folding of each edge away from its rest angle.

\begin{figure}
    \centering
    \includegraphics[width=\linewidth]{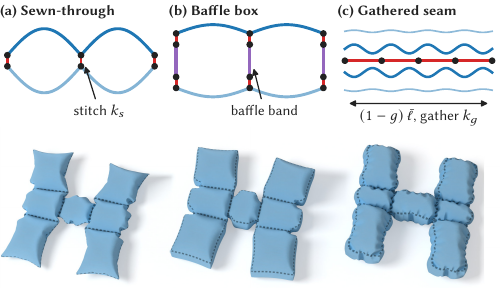}
    \caption{\textbf{Seams.}~~(a) A sewn-through seam stitches the two layers vertex to vertex (red). (b) A baffle band (violet) is stitched to both layers. (c) Top view of a seam. The gather energy holds the seam at the length $(1-g)\,\bar{\ell}$, so the fabric next to it puckers. Below them, the letter H is built each way and inflated to 20\,Pa by the forward problem of \autoref{sec:init}. The sewn-through pillow in (a) and the baffle box in (b) are cut from one pattern that narrows where two chambers meet. The pillow in (c) is a baffle box of the plain letter with $g=0.2$.}\label{fig:seams_model}
    \Description{}
\end{figure}

\paragraph{Stitches}
A quilt consists of two layers sewn together along lines, and a baffle-box pillow adds a strip of fabric, the baffle band, between neighboring chambers (\autoref{fig:seams_model}). We model a seam as vertex--vertex stitches. Each stitch pairs a vertex of one piece of fabric with a vertex of the piece it is sewn to, and a stiff spring pulls the two together,
\begin{equation}\label{eq:stitch}
  E_s(\vec{x}) = \sum_{(i,j)\in\mathcal{S}} k_s\,\norm{\vec{x}_i - \vec{x}_j}^2 .
\end{equation}
Here, $\mathcal{S}$ is the set of stitched vertex pairs, $\vec{x}_i$ and $\vec{x}_j$ the positions of the two vertices, and $k_s$ the stitch stiffness. A sewn-through seam stitches the two layers to each other, and a baffle band is stitched to both layers along its long edges.

\paragraph{Gather}
Stitches keep the pieces together, but they do not decide how much fabric a seam holds. When a chamber inflates, it pulls the fabric toward its seams, and a real quilt gathers this fabric along the seam into fine puckers. We reproduce this with a spring on every seam edge that shortens the seam,
\begin{equation}\label{eq:seamspring}
  E_g(\vec{x}) = \sum_{e\in\mathcal{E}_g} \frac{k_g}{2\,\bar{\ell}_e}\Big(\ell_e(\vec{x}) - (1-g)\,\bar{\ell}_e\Big)^2 .
\end{equation}
Here, $\mathcal{E}_g$ is the set of edges along the seams, $\ell_e$ the current length of edge $e$, $k_g$ the gather stiffness and $g\in[0,1)$ the gather, i.e., the fraction by which the seam is shortened. In other words, the seam is held shorter than the pattern, and the fabric beside it must buckle, which produces the shirring of a real quilt (\autoref{fig:seams_model}c).

%% file: filler.tex
\subsection{The filler}\label{sec:filler}
Down and batting are loose assemblies of fibers. They compact by an order of magnitude under load, show hysteresis when unloaded, and recover their loft slowly afterwards. Common MPM materials, such as snow~\cite{stomakhin2013snow} or sand~\cite{klar2016drucker}, do not show this behavior. We model it with one energy, one plastic variable and one rate law.

\paragraph{Elasticity}
Van Wyk~\shortcite{vanwyk1946} derived the pressure of a fiber assembly from the bending of the fibers between their contacts, $p(J) = k_p\,(J^{-3}-1)$. Here, $J=\det\mat{F}$ is the volume ratio, which is one at rest loft, and $k_p$ is a stiffness of a few pascals for down. Since $p$ depends on $J$ alone, it derives from the energy density
\begin{equation}\label{eq:vanwyk}
  \Psi_{\text{vol}}(J) = k\,\big(J + \tfrac12 J^{-2} - \tfrac32\big), \qquad -\Psi_{\text{vol}}'(J) = p(J),
\end{equation}
where $k=k_p$ in compression and $k=k_t\ll k_p$ in tension, since a wad of fibers has almost no tensile strength. A volumetric energy alone has no shear resistance, and the filler would slump like a fluid. We therefore add a shear term,
\begin{equation}\label{eq:fillerpsi}
  \Psi(\mat{F}) = \Psi_{\text{vol}}(J_e) + \mu_0\,\norm{\dev\bm{\epsilon}}^2 ,
\end{equation}
where $\bm{\epsilon}$ is the Hencky strain of the elastic deformation, $\dev$ its deviatoric part, $\mu_0$ the shear modulus and $J_e$ the elastic volume ratio defined next.

\begin{figure}
    \centering
    \includegraphics[width=\linewidth]{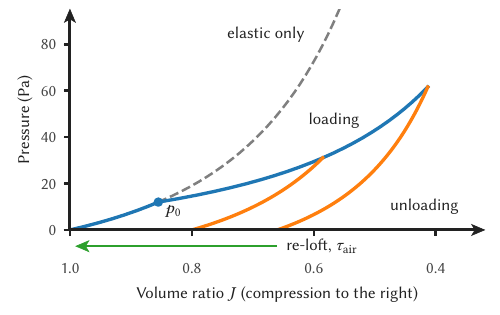}
    \caption{\textbf{The filler under a loading cycle} ($k_p=20$\,Pa, $\chi=1$, $p_0=12$\,Pa). The elastic law alone (dashed) returns along the same curve. With plasticity, loading follows the yield curve (blue), and unloading leaves a permanent compaction (orange), which the re-loft removes over time (green).}\label{fig:fillerlaw}
    \Description{}
\end{figure}

\paragraph{Compaction and re-loft}
Under a heavy load, the fibers slip against each other and the filler compacts. Once the load is gone, the bent fibers slowly push back as air re-enters. We capture both with the split $J = J_e J_p$ into an elastic and a plastic volume ratio, in which only $J_e$ produces pressure. The filler compacts plastically when its pressure reaches the yield pressure
\begin{equation}\label{eq:yield}
  p_y(J_p) = \chi\,k_p\,(J_p^{-3}-1) + p_0,
\end{equation}
where $p_0$ is the initial yield pressure and $\chi$ a hardening fraction. Between loads, $J_p$ relaxes back to one,
\begin{equation}\label{eq:reloft}
  \dot J_p = (1-J_p)/\tau_{\text{air}},
\end{equation}
with the re-loft time $\tau_{\text{air}}$. As shown in \autoref{fig:fillerlaw}, loading follows the yield curve, unloading follows a steeper elastic curve, and the gap between the two is the hysteresis of fiber slip~\cite{carnaby1989hysteresis}.

To be used in MPM Lite, the model must also run backward. MPM Lite transfers the Kirchhoff stress $\bm{\tau}_c$ to each cell and recovers the stretch reference $\mat{S}_c$ that produces it (\autoref{sec:bg_mpm}), so the stress law of Eq.~\eqref{eq:fillerpsi} has to be inverted at every cell and every step. For a general material, this is a nonlinear solve over a symmetric matrix. For our model, the inversion separates into a deviatoric and a volumetric part,
\begin{equation}\label{eq:fillerinv}
\begin{gathered}
  \dev\bm{\epsilon} = \frac{\dev\bm{\tau}_c}{2\mu_0},\qquad \tfrac13\tr\bm{\tau}_c = k\,\big(J_e - J_e^{-2}\big),\\
  \mat{S}_c = \exp\!\Big(\dev\bm{\epsilon} + \tfrac13\ln(J_e J_p)\,\mat{I}\Big).
\end{gathered}
\end{equation}
Here, the first relation gives the deviatoric strain in closed form, since the shear term is quadratic in the Hencky strain. The second relation is a scalar equation for $J_e$, and its right side is strictly increasing in $J_e$, so a few Newton iterations find its unique root. The plastic ratio $J_p$ of the cell is the volume-weighted average over its particles. In other words, the inversion costs one scalar root per cell, and the stretch reference then follows from the matrix exponential of the recovered strain.

\begin{figure*}
    \centering
    \includegraphics[width=\textwidth]{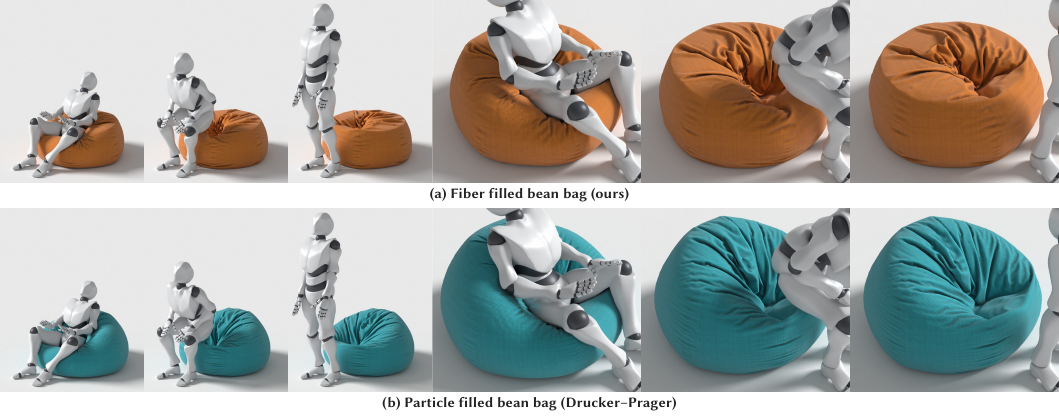}
    \caption{\textbf{Two bean bags.}~~A robot sits down on (a) a bean bag filled with fibers, modeled by our filler, and (b) a bean bag filled with bead particles, modeled by the Drucker--Prager model, and stands up again. The left three images show the sit from the front, the right three the seat from the side, each when seated, while standing up and after standing up. The fibers compact under the robot and re-loft once it has left, whereas the beads flow aside and keep the dent.}\label{fig:beanbag}
    \Description{}
\end{figure*}

As an example, we model two kinds of bean bag found on the market, one filled with fibers and one filled with bead particles, and let a robot sit down on each and stand up again (\autoref{fig:beanbag}). The fibers follow our model with $k_p=20$\,Pa, $k_t=0.2$\,Pa, $\mu_0=20$\,Pa, $p_0=12$\,Pa, $\chi=1$ and $\tau_{\text{air}}=1.5$\,s, and weigh 1.2\,kg. The beads follow the classical Drucker--Prager model~\cite{klar2016drucker} with a Young's modulus of 30\,kPa, a Poisson's ratio of 0.3 and a friction angle of $20^\circ$, and weigh 8.5\,kg. Under the robot, the fibers compact, while the beads flow aside and the bag bulges around the robot. Once the robot stands up, the fibers slowly re-loft and the bag regains its volume, whereas the beads keep the dent. We leave the detailed ablation of each term of our model to \autoref{sec:results_filler}.

%% file: admm.tex
\section{Consensus Coupling}\label{sec:admm}
We now return to the coupled step of Eq.~\eqref{eq:coupledcon}. A monolithic Newton solve would need one linear system over the garment vertices and the grid nodes, in which the active set of the contact solver changes from iteration to iteration and the grid changes from step to step. A simple split solves the garment with the filler frozen and then the filler with the garment frozen. In such a split, however, the force that the fabric receives within one step comes only from the particles that touch it, while a resting quilt must carry the weight of all its filling (\autoref{sec:bound}). Our goal is a splitting in which both solvers stay implicit and the response of the whole filler reaches the fabric within the step. To this end, we give the two solvers separate copies of the interface and ask them to agree, which is the consensus form of ADMM~\cite{boyd2011admm}.

\subsection{Interface particles and their copies}\label{sec:interface}
In the garment system, a filler particle is a thick point of radius $r$, so that a layer of particles forms a surface that the fabric cannot pass (in our case, we use $r = \Delta x/\sqrt[3]{\text{ppc}}$, i.e., the particle spacing, where $\Delta x$ is the finest grid spacing and ppc the number of particles per cell). Only a thin layer of the filler can reach the fabric within one step. We collect these particles in the interface set
\begin{equation}\label{eq:band}
  \mathcal{I} = \Big\{\, p \;:\; d_p(\vec{x}^t) < \eta\,\ell_p + \bar{r} \,\Big\},\qquad \bar{r} = r + \delta .
\end{equation}
Here, $d_p(\vec{x}^t)$ is the distance from particle $p$ to the garment at the start of the time step, $\ell_p$ the travel of the particle predicted over the time step, $\eta>1$ a safety factor, $\delta$ the contact offset of Eq.~\eqref{eq:garmentcon}, read as the fabric thickness, and $\bar{r}$ the contact reach, i.e., the distance at which the particle touches the fabric. The set is rebuilt at every step. A particle outside $\mathcal{I}$ is not seen by the garment solver, so we verify it against the solved garment at the end of the step. A crossing discards the step of both systems and repeats it with a larger $\eta$.

For each $p\in\mathcal{I}$ we introduce a copy $\vec{z}_p\in\mathbb{R}^3$ of its end position, which belongs to the garment system, and require that it agrees with the particle,
\begin{equation}\label{eq:consensus}
  \vec{z}_p = \vec{x}^n_p + (\mat{P}\vec{v})_p, \qquad p\in\mathcal{I}.
\end{equation}
The contact between the garment and the filler then becomes the contact between the garment and the copies, $C(\vec{x},\vec{z})$, a set of point--triangle pairs with the copy as the point and $r$ as its thickness. The coupled step of Eq.~\eqref{eq:coupledcon} becomes
\begin{equation}\label{eq:problem}
  \min_{\vec{x},\vec{z},\vec{v}}\; \underbrace{\mathcal{L}_A(\vec{x}) + C(\vec{x},\vec{z})\vphantom{\big(}}_{\text{garment}} + \underbrace{E_B(\vec{v})\vphantom{\big(}}_{\text{filler}} \quad\text{s.t.}\quad \vec{z}_p = \vec{x}^n_p + (\mat{P}\vec{v})_p,\ p\in\mathcal{I}.
\end{equation}
Intuitively, $\vec{z}_p$ is the garment's view of the particle and $\vec{x}^n_p + (\mat{P}\vec{v})_p$ is the filler's. The objective is now separable. All contact lives in the garment term, which the solver of \autoref{sec:bg_al} handles, the constitutive model of the filler lives in the filler term, which the solver of \autoref{sec:bg_mpm} handles, and the two are joined only by a constraint that is linear in $\vec{z}$ and in $\vec{v}$.

\subsection{Consensus ADMM}\label{sec:admm_steps}
\begin{figure}
    \centering
    \includegraphics[width=\linewidth]{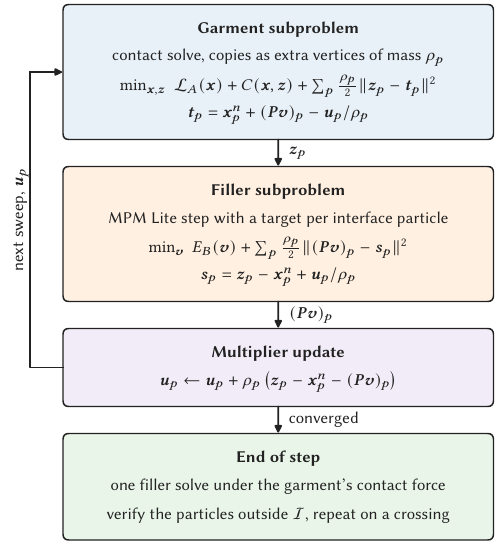}
    \caption{\textbf{One time step of the consensus ADMM.}~~The garment subproblem is the contact solver of \autoref{sec:bg_al} with the copies $\vec{z}_p$ as extra vertices of mass $\rho_p$ and inertia target $\vec{t}_p$. The filler subproblem is the MPM Lite step with a quadratic target $\vec{s}_p$ on the displacement of each interface particle. The multiplier update closes the sweep, and the sweeps repeat until the copies and the particles agree. At the end of the step, one more filler solve under the garment's contact force balances the exchanged momentum exactly.}\label{fig:admm}
    \Description{}
\end{figure}

We solve Eq.~\eqref{eq:problem} with ADMM. Each constraint of Eq.~\eqref{eq:consensus} receives a multiplier $\vec{u}_p\in\mathbb{R}^3$, in units of a force times $h^2$ like the contact multipliers $\lambda_i$ of \autoref{sec:bg_al}, and a penalty weight $\rho_p>0$ in units of mass. With the consensus residual $\vec{e}_p = \vec{z}_p - \vec{x}^n_p - (\mat{P}\vec{v})_p$, the augmented Lagrangian reads
\begin{equation}\label{eq:lagrangian}
  \mathcal{L}_\rho(\vec{x},\vec{z},\vec{v},\vec{u}) = \mathcal{L}_A(\vec{x}) + C(\vec{x},\vec{z}) + E_B(\vec{v}) + \sum_{p\in\mathcal{I}}\Big(\vec{u}_p^\top\vec{e}_p + \tfrac{\rho_p}{2}\,\norm{\vec{e}_p}^2\Big).
\end{equation}
One sweep of ADMM minimizes $\mathcal{L}_\rho$ over $(\vec{x},\vec{z})$, then over $\vec{v}$, and then updates the multipliers (\autoref{fig:admm}). Each of the two minimizations is a step of an existing solver with one small addition.

\paragraph{Garment subproblem}
With $\vec{v}^k$ and $\vec{u}^k$ from sweep $k$, the terms of $\mathcal{L}_\rho$ that depend on $(\vec{x},\vec{z})$ are
\begin{equation}\label{eq:shellstep}
  \mathcal{L}_A(\vec{x}) + C(\vec{x},\vec{z}) + \sum_{p\in\mathcal{I}} \tfrac{\rho_p}{2}\,\norm{\vec{z}_p - \vec{t}_p}^2,
  \qquad \vec{t}_p = \vec{x}^n_p + (\mat{P}\vec{v}^k)_p - \vec{u}^k_p/\rho_p .
\end{equation}
This is exactly the garment step of \autoref{sec:bg_al} with one extra vertex per copy. The vertex has the mass $\rho_p$, the inertia target $\vec{t}_p$, the contact thickness $r$ and no elastic energy, which is the second feature of the contact solver noted in \autoref{sec:bg_al}. Its intersection-free state starts at the particle's position at the start of the step, which the verification of the previous step has certified, so the collision detection, the active set and the friction of the solver apply to the copies unchanged. A particle keeps its vertex while it stays in $\mathcal{I}$, and with it the contact pairs and their multipliers $\lambda_i$, which warm-start the next step.

\paragraph{Filler subproblem}
With $\vec{z}^{k+1}$ and $\vec{u}^k$ fixed, the terms that depend on $\vec{v}$ are
\begin{equation}\label{eq:fillerstep}
  E_B(\vec{v}) + \sum_{p\in\mathcal{I}} \tfrac{\rho_p}{2}\,\norm{(\mat{P}\vec{v})_p - \vec{s}_p}^2,
  \qquad \vec{s}_p = \vec{z}^{k+1}_p - \vec{x}^n_p + \vec{u}^k_p/\rho_p ,
\end{equation}
i.e., the implicit MPM Lite step with one convex quadratic per interface particle. Since $(\mat{P}\vec{v})_p$ is linear in $\vec{v}$, the gradient of the term at node $i$ is $h\rho_p w_{ip}\big((\mat{P}\vec{v})_p - \vec{s}_p\big)$ and its Hessian block between nodes $i$ and $j$ is $h^2\rho_p w_{ip}w_{jp}\mat{I}$, which is assembled like the mass matrix. As noted in \autoref{sec:bg_mpm}, MPM Lite solves this problem again from the same start state in every sweep. The particles unload to the grid once per step, Newton is warm-started from the previous sweep, and the particles load and advect only at the end of the step.

\paragraph{Multiplier update}
The sweep ends with the multiplier update:
\begin{equation}\label{eq:dual}
  \vec{u}^{k+1}_p = \vec{u}^k_p + \rho_p\,\big(\vec{z}^{k+1}_p - \vec{x}^n_p - (\mat{P}\vec{v}^{k+1})_p\big).
\end{equation}
At convergence, $\vec{e}_p=\vec{0}$ and $\vec{u}_p = \rho_p(\vec{z}_p-\vec{t}_p)$, so $\vec{u}_p/h^2$ is the contact force that the garment exerts on particle $p$. In other words, the multiplier is the force exchanged at the interface, and it is the response of the whole filler body, because the filler subproblem solves for all grid velocities at once. The multipliers carry over from step to step. We measure convergence by the primal residual, the largest gap between a copy and its particle, and by the dual residual, the change of the filler's displacement between sweeps expressed as a force,
\begin{equation}\label{eq:residuals}
  R_{\text{p}} = \max_{p}\norm{\vec{e}_p}, \qquad R_{\text{d}} = \max_{p}\, \frac{\rho_p}{h^2}\,\norm{(\mat{P}\vec{v}^{k+1})_p - (\mat{P}\vec{v}^{k})_p} .
\end{equation}
Here, $h R_{\text{d}}$ is the momentum that the interface would create if the step ended now. The dual residual watches only the filler, so we also measure the change of the displacement between two sweeps, $R_{\text{x}} = \max\big(\norm{\vec{x}^{k+1} - \vec{x}^{k}}_{\text{rms}}, \norm{\mat{P}\vec{v}^{k+1} - \mat{P}\vec{v}^{k}}_{\text{rms}}\big)$ over the garment vertices and the interface particles. The sweeps stop when
\begin{equation}\label{eq:stop}
  R_{\text{p}} \le \epsilon_{\text{p}} r,\;\; R_{\text{d}} \le \epsilon_{\text{d}} f_{\max},\;\; R_{\text{x}} \le \epsilon_x, \quad f_{\max} = \max_p \frac{\rho_p}{h^2}\norm{\vec{z}_p - \vec{t}_p} .
\end{equation}
Here, $f_{\max}$ is the largest coupling force of the sweep, $\epsilon_{\text{p}}$ and $\epsilon_{\text{d}}$ are relative tolerances, and $\epsilon_x$ is the stopping rule of Newton's method on the displacement, shared with the monolithic Newton solve of \autoref{sec:results_compare}.

\paragraph{Discussion}\label{sec:admm_rho}
Our iteration is a Douglas--Rachford splitting~\cite{douglas1956numerical,yuan2026knitwear} on the copies, which has no convergence guarantee for these nonconvex energies. In practice, a handful of sweeps per time step usually suffices, helped by three practical rules. First, the penalty weight $\rho_p$ acts like a spring between a copy and its particle. A weak spring lets the two drift apart, and a stiff one makes the copy too heavy for the garment to move, so both slow down the sweeps. On a single contact, the sweeps converge fastest when $\rho_p = \sqrt{m_A m_B}$, i.e., the geometric mean of the effective masses $m_A$ and $m_B$ of the two sides. On the filler side, the push drags the neighbors of the particle along through the stiffness of the filler, the farther the larger the time step size $h$. The effective mass of the filler side therefore grows with $h$, and we initialize $\rho_p$ proportional to the particle mass and to $h$. The load, however, varies greatly over a garment, e.g., a copy at the bottom of a resting quilt carries all the filler above it, while one on a falling garment carries almost nothing. We therefore adjust $\rho_p$ per copy during the sweeps by residual balancing~\cite{boyd2011admm}, i.e., we raise it when the gap of the copy dominates and lower it when the change of its force dominates, with damped steps for stability on impacts. Second, the contact solver lags friction, i.e., it builds the normal forces and tangent bases once per solve. Rebuilt in every sweep, friction iterates together with the sweeps and makes them oscillate on sliding contacts, so we build it once per time step and reuse it. Third, the contact solver activates a pair only when CCD reports it as blocking, so a slowly moving copy can approach the fabric unnoticed and is then pushed out abruptly. We therefore also activate, at the start of each time step, the pair between each close copy and its nearest triangle, which stays slack until the copy reaches the offset $\delta$.

\subsection{Momentum balance at the end of the step}\label{sec:admm_dual}
ADMM stops after a finite number of sweeps, and the copies and the particles then still differ by a small gap under the chosen tolerance. If we simply took the grid velocities of the last sweep, the impulse that the filler receives would differ from the one that the garment receives, and the interface would create momentum. We therefore end the step with one more filler solve, in which the contact force of the last garment subproblem is applied as a load instead of the target term,
\begin{equation}\label{eq:commit}
  \min_{\vec{v}}\; E_B(\vec{v}) - \sum_{p\in\mathcal{I}} \rho_p\,(\vec{z}_p - \vec{t}_p)^\top(\mat{P}\vec{v})_p .
\end{equation}
Here, $\rho_p(\vec{z}_p - \vec{t}_p)/h^2$ is the contact force on copy $p$ in the last garment subproblem. The garment has received the opposite force through contact pairs whose distance gradients sum to zero, so the impulses on the two systems are equal and opposite, whatever the number of sweeps. What remains open at the sweep budget is therefore the gap, not the momentum. \autoref{alg:step} summarizes the whole time step.

\begin{algorithm}[t]
  \caption{One time step of the coupled system}\label{alg:step}
  \small
  \KwIn{garment $\vec{x}^t,\vec{v}^t$, particles $\vec{x}^n_p$, multipliers $\vec{u}$, weights $\rho_p$}
  \KwOut{garment $\vec{x}^{t+1},\vec{v}^{t+1}$, particles $\vec{x}^{n+1}_p$}
  $\mathcal{I} \leftarrow \{\, p : d_p(\vec{x}^t) < \eta\,\ell_p + \bar{r} \,\}$\tcp*{Eq.~\eqref{eq:band}}
  unload the particles to the grid, $\vec{v}^0 \leftarrow \vec{v}^n$, $k \leftarrow 0$\;
  \Repeat{$R_{\text{p}} \le \epsilon_{\text{p}} r$, $R_{\text{d}} \le \epsilon_{\text{d}} f_{\max}$ \textbf{and} $R_{\text{x}} \le \epsilon_x$}{
    $\vec{t}_p \leftarrow \vec{x}^n_p + (\mat{P}\vec{v}^k)_p - \vec{u}^k_p/\rho_p$\;
    $(\vec{x}^{k+1},\vec{z}^{k+1}) \leftarrow \arg\min\limits_{\vec{x},\vec{z}}\, \mathcal{L}_A(\vec{x}) + C(\vec{x},\vec{z}) + \sum_{p} \tfrac{\rho_p}{2}\norm{\vec{z}_p - \vec{t}_p}^2$\;\label{alg:line_garment}
    $\vec{s}_p \leftarrow \vec{z}^{k+1}_p - \vec{x}^n_p + \vec{u}^k_p/\rho_p$\;
    $\vec{v}^{k+1} \leftarrow \arg\min\limits_{\vec{v}}\, E_B(\vec{v}) + \sum_{p} \tfrac{\rho_p}{2}\norm{(\mat{P}\vec{v})_p - \vec{s}_p}^2$\;\label{alg:line_filler}
    $\vec{u}^{k+1}_p \leftarrow \vec{u}^k_p + \rho_p\big(\vec{z}^{k+1}_p - \vec{x}^n_p - (\mat{P}\vec{v}^{k+1})_p\big)$\;
    update $\rho_p$ by residual balancing, $k \leftarrow k+1$\;
  }
  $\vec{v} \leftarrow \arg\min\limits_{\vec{v}}\, E_B(\vec{v}) - \sum_{p} \rho_p(\vec{z}_p - \vec{t}_p)^\top(\mat{P}\vec{v})_p$\tcp*{Eq.~\eqref{eq:commit}}
  \lIf{$d_q(\vec{x}) < \bar{r}$ for some $q\notin\mathcal{I}$}{increase $\eta$ and restart the step}
  load the particles, $\vec{x}^{n+1}_p \leftarrow \vec{x}^n_p + (\mat{P}\vec{v})_p$, update $\mat{F}_p$ and $J_{p}$\;
\end{algorithm}

\subsection{Relation to the frozen-force split}\label{sec:bound}
\begin{figure}
    \centering
    \includegraphics[width=\linewidth]{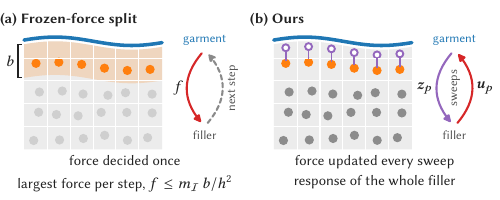}
    \caption{\textbf{The frozen-force split and our coupling.}~~(a) In the frozen-force split, the force $f$ is decided once in the garment step, where only the particles inside the contact band of width $b$ (orange) take part, as free masses. The largest force that the garment can pass to the filler in one time step is thus $m_{\mathcal{I}}\,b/h^2$, where $m_{\mathcal{I}}$ is the mass of the band and $h$ the time step. The rest of the filler (faded) is then advanced under this frozen force, explicitly or implicitly, and its response reaches the garment only in the next time step (dashed). (b) In our coupling, every interface particle has a copy $\vec{z}_p$ (violet) in the garment system. The sweeps pass the copies to the filler and the multipliers $\vec{u}_p$ back to the garment within the same time step, so the force on the garment is the response of the whole filler.}\label{fig:bound}
    \Description{}
\end{figure}

The coupling of Li et al.~\shortcite{li2024dynamicduo} solves Eq.~\eqref{eq:problem} in a single pass. The particles of $\mathcal{I}$ enter the garment step as unknowns with mass only, the contact converges, and the force on each particle is frozen and applied to the filler as a constant external force, which Li et al. integrate with explicit MPM substeps. In our terms, this is a single sweep of \autoref{alg:step} with $\vec{u}=\vec{0}$, after which the filler is advanced under the frozen force. The force is thus decided in the garment step, where the filler is represented only by the band of interface particles as free masses (\autoref{fig:bound}a). The mass and stiffness of the interior reach the garment only one time step later, through the velocities of the band. Within a time step, the force $f$ that the garment exerts on the filler is therefore bounded,
\begin{equation}\label{eq:bound}
  f \le \frac{m_{\mathcal{I}}\, b}{h^2}.
\end{equation}
Here, $m_{\mathcal{I}}$ is the mass of the particles within the contact band, $b$ the width of the band and $h$ the time step. Intuitively, stopping free masses that approach the fabric at the speed $v$ takes the force $m_{\mathcal{I}}\,v/h$, and a particle faster than $b/h$ crosses the band within one step without being stopped. In other words, the largest force that the garment can pass to the filler in one time step is set by the band alone, however heavy or stiff the filler behind it is. This bound has two consequences. First, a filler of mass $M$ that rests on the fabric needs the force $Mg$, where $g$ is the gravitational acceleration, so the split holds it only if $Mg \ll m_{\mathcal{I}}\,b/h^2$. Second, an impact at the relative speed $v_{\text{rel}}$ is stopped only if $v_{\text{rel}}\,h < b$. Otherwise, the particles pass through the fabric.
Note that this bound does not depend on how the filler is integrated once the force is frozen. Replacing the explicit substeps by an implicit MPM step changes how the filler responds to the frozen force, but not the force itself. In our coupling, the bound is removed by the iteration (\autoref{fig:bound}b). In every sweep, the multipliers carry the response of the whole filler back into the garment subproblem, so the force that the garment exerts at the end of the time step balances the whole filler rather than the band alone. We compare the two couplings on the same solvers in \autoref{sec:results_compare}.

%% file: initialization.tex
\section{Sag-Free Initialization}\label{sec:init}
\begin{figure*}
    \centering
    \includegraphics[width=\textwidth]{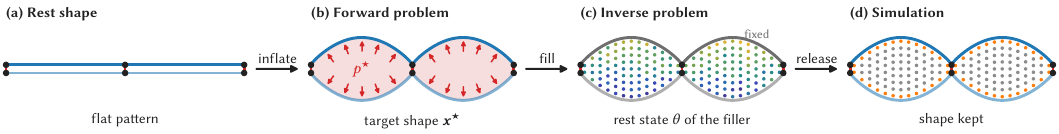}
    \caption{\textbf{Sag-free initialization.}~~(a) The rest shape of the shell is the flat pattern. (b) The forward problem inflates the shell alone under the target pressure (red) to the target shape $\vec{x}^\star$. (c) The inverse problem holds the shell fixed (gray) and solves for the rest state of every filler particle (colored) such that the filler is in equilibrium under its weight and exerts the target pressure on the shell. (d) Released, the garment keeps its shape.}\label{fig:init_scheme}
    \Description{}
\end{figure*}

The coupled step needs a state to start from, and for a filled garment none is given. The input is the flat sewing pattern, which is the rest shape of the shell, together with a target pressure $p^\star$ that says how plump the garment should be. A naive initialization places the filler at its rest loft inside a guessed shape. The filler then exerts no pressure, or an arbitrary one, and the garment deflates or swells as soon as the simulation starts, much like an elastic body sags when its given shape is taken as its rest shape~\cite{twigg2011sagfree,hsu2022sagfree}. Following sag-free initialization, we prescribe the start shape as a static equilibrium and solve for the rest state that makes it one. Since here the start shape is not given either, we split the task into a forward problem for the shell and an inverse problem for the filler (\autoref{fig:init_scheme}).

\subsection{Problem statement}\label{sec:init_problem}
A filled garment is in static equilibrium when both systems carry zero net force at zero velocity,
\begin{equation}\label{eq:static}
  \nabla E(\vec{x}) = \vec{f}(\vec{x},\theta) + \vec{f}_c(\vec{x}) + \mat{M}\vec{g}, \qquad \nabla\!\cdot\bm{\sigma} + \rho\,\vec{g} = \vec{0}.
\end{equation}
Here, $\vec{g}$ is the gravity, $\vec{f}$ the force that the filler exerts on the shell, $\vec{f}_c$ the contact force of the shell with itself and with its support, $\bm{\sigma}$ and $\rho$ the stress and density of the filler, and $\theta$ the rest state of the filler, i.e., the rest volume, deformation gradient and plastic volume ratio of every particle. Every amount of filler has its own equilibrium, so Eq.~\eqref{eq:static} alone does not fix the state. We therefore prescribe the target pressure $p^\star$ that the filler exerts on the walls of each chamber, a constant in the simplest case. This requirement splits the problem in two. First, with the filler replaced by the target pressure $p^\star$, the first equation of Eq.~\eqref{eq:static} involves the shell alone. This is the forward problem, and its solution is the target shape $\vec{x}^\star$. Second, with $\vec{x}^\star$ fixed, the inverse problem asks for the rest state $\theta$ whose filler exerts exactly the target pressure $p^\star$. Together, $\vec{x}^\star$ and $\theta$ then satisfy Eq.~\eqref{eq:static}.

\subsection{Forward problem}\label{sec:init_forward}
The target shape $\vec{x}^\star$ minimizes the potential energy of the shell under the target pressure,
\begin{equation}\label{eq:forward}
  \vec{x}^\star = \arg\min_{\vec{x}}\; E(\vec{x}) - \Pi(\vec{x}) \quad\text{s.t.}\quad d_i(\vec{x})\ge\delta,\ i\in\mathcal{C},
\end{equation}
where the constraints are the contact constraints of Eq.~\eqref{eq:garmentcon} and
\begin{equation}\label{eq:pressurework}
  \Pi(\vec{x}) = \sum_k \int_{\mathcal{V}_k(\vec{x})} p^\star\, dV
\end{equation}
is the work of the target pressure. Here, $\mathcal{V}_k(\vec{x})$ is the region enclosed by chamber $k$, which is well defined because every chamber is a closed surface. Intuitively, moving the shell outward by a small volume $\delta V$ at a point where the target pressure is $p^\star$ gains the work $p^\star\,\delta V$. The gradient of $\Pi$ is therefore the pressure force $\vec{f}_p$ on the vertices, i.e., the target pressure at each vertex times its area-weighted normal. For a constant target pressure, $\Pi = p^\star \sum_k |\mathcal{V}_k(\vec{x})|$ is the pressure times the enclosed volume.

We minimize Eq.~\eqref{eq:forward} with the garment solver of \autoref{sec:bg_al} by discarding the velocities after every step. Each step of Eq.~\eqref{eq:EA} then starts at rest, $\tilde{\vec{x}} = \vec{x}^j$, and solves
\begin{equation}\label{eq:proximal}
  \vec{x}^{j+1} = \arg\min_{\vec{x}}\; \tfrac{1}{2h^2}\norm{\vec{x}-\vec{x}^j}^2_{\mat{M}} + E(\vec{x}) - \Pi(\vec{x}) \quad\text{s.t.}\quad d_i(\vec{x})\ge\delta .
\end{equation}
The first term keeps the step close to the previous iterate, so Eq.~\eqref{eq:proximal} is an implicit step of gradient descent on Eq.~\eqref{eq:forward}, and every iterate stays intersection-free. The flat pattern encloses no volume and is a saddle point, so we start from a slightly domed shape and ramp the pressure and the seam gather up over the first steps. At its minimum, Eq.~\eqref{eq:proximal} satisfies $\nabla E(\vec{x}^{j+1}) - \vec{f}_p(\vec{x}^{j+1}) = -\mat{M}(\vec{x}^{j+1}-\vec{x}^j)/h^2$ away from contact, so the displacement per step measures the net force that remains. The iteration stops when this force per area, $r_F = \rho_A\,\norm{\vec{x}^{j+1}_v - \vec{x}^j_v}/h^2$ over the vertices $v$ with the areal density $\rho_A$ of the fabric, falls below $\epsilon_F\,p^\star$.

\begin{figure*}
  \centering
  \includegraphics[width=\textwidth]{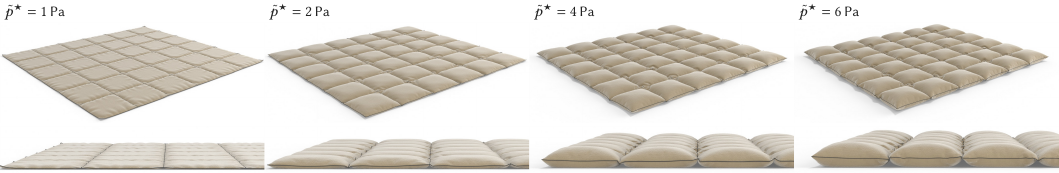}
  \caption{\textbf{Target shapes.}~~The forward problem inflates a king-size quilt resting on a flat support under the hydrostatic target pressure (Eq.~\eqref{eq:hydro}), with $\tilde{p}^\star$ set to 1, 2, 4 and 6\,Pa. Top, the whole quilt in perspective. Bottom, the chambers seen from the front. A higher target pressure gives plumper chambers.}\label{fig:init_targets}
\end{figure*}

\paragraph{Hydrostatic target}
Since the fabric is nearly inextensible, a garment without weight inflates to almost the same taut shape at any pressure~\cite{paulsen1994mylar}. How plump a resting quilt looks is instead decided by the balance between pressure and weight. For a garment on a support, we therefore replace the constant target pressure by the hydrostatic pressure of the filler seen as a heavy fluid,
\begin{equation}\label{eq:hydro}
  p^\star(y) = \max\!\big(0,\; \tilde{p}^\star - \rho_0\,\norm{\vec{g}}\,(y-y_0)\big),
\end{equation}
where $\tilde{p}^\star$ is the target pressure set by the user, i.e., the constant $p^\star$ used so far, $y$ is the height, $y_0$ the height of the support, $\rho_0$ the density of the filler at rest loft and $\norm{\vec{g}}$ the magnitude of the gravity $\vec{g}$. In other words, the target pressure $p^\star(y)$ takes the user's value $\tilde{p}^\star$ at the support and decreases with height, and the clamp states that a loose filler cannot pull. The work $\Pi$ of Eq.~\eqref{eq:pressurework} then integrates $p^\star(y)$ over the region of each chamber, and it remains a potential because $p^\star(y)$ depends on the position alone. As an example, \autoref{fig:init_targets} shows a king-size quilt resting on a flat support, inflated under the hydrostatic target at four settings of $\tilde{p}^\star$. The higher the setting, the plumper the chambers, and each target shape balances the target pressure against the weight of the shell.

\subsection{Inverse problem}\label{sec:init_inverse}
Given the target shape $\vec{x}^\star$, the inverse problem seeks the rest state of the filler, i.e., for every particle $q$ its rest volume $V^0_q$, its elastic deformation gradient $\mat{F}_q$ and its plastic volume ratio $J_{p,q}$,
\begin{equation}\label{eq:theta}
  \theta = \big\{ (V^0_q,\, \mat{F}_q,\, J_{p,q}) \big\}_q ,
\end{equation}
such that the garment does not move when the simulation begins. Following Hsu et al.~\shortcite{hsu2022sagfree}, we state it as minimizing the deformation after the release,
\begin{equation}\label{eq:inverse}
\begin{aligned}
  \min_{\theta}\;\; & \norm{\vec{x} - \vec{x}^\star}^2\\
  \text{s.t.}\;\; & \nabla E(\vec{x}) = \vec{f}(\vec{x},\theta) + \vec{f}_c(\vec{x}) + \mat{M}\vec{g},\\
  & \nabla\!\cdot\bm{\sigma}(\theta) + \rho\,\vec{g} = \vec{0}.
\end{aligned}
\end{equation}
Here, the constraints are the static equilibrium of Eq.~\eqref{eq:static} with the filler in rest state $\theta$, and $\bm{\sigma}(\theta)$ is the stress of this filler. In other words, $\vec{x}$ is the shape at which the shell comes to rest after the release. Since the equilibrium is not unique, $\vec{x}$ is the one that the coupled simulation reaches when it starts from $\vec{x}^\star$. The minimum is zero when $\vec{x}^\star$ itself satisfies the constraints. Since $\vec{x}^\star$ balances the pressure $p^\star$ in the forward problem, this holds as soon as the filler pushes on the shell with exactly $p^\star$ and is itself in equilibrium under its weight.

Solving Eq.~\eqref{eq:inverse} directly is impractical. It has about ten unknowns per particle for hundreds of thousands of particles, and every evaluation of its constraints, i.e., of the shape $\vec{x}$ that a rest state leads to, is a simulation of the coupled system, through which no derivative is available. We instead exploit the structure of the problem. In the continuum, the rest state has a closed form. The discretization perturbs it mainly by lowering the pressure level of each chamber as a whole, so the remaining problem has one scalar unknown per chamber.

\paragraph{Continuum solution}
The hydrostatic stress $\bm{\sigma} = -p^\star\mat{I}$ pushes on the walls with exactly the pressure $p^\star$, and it satisfies the equilibrium of the filler in Eq.~\eqref{eq:static} below the free surface. The filler of \autoref{sec:filler} reaches this stress under a pure compression. Let $J^\star(p) = (1+p/k_p)^{-1/3}$ be the volume ratio at which van Wyk's law gives the pressure $p$. Then the rest state
\begin{equation}\label{eq:reststate}
  \mat{F} = J^\star(p^\star)^{1/3}\,\mat{I}, \qquad J_p = 1
\end{equation}
produces the stress $-p^\star\mat{I}$ everywhere, and it stays elastic as long as $p^\star$ is below the yield pressure $p_0$. Note that the amount of filler is not an input. Material of current volume $v$ has the rest volume $v/J^\star$, so the fill of the garment follows from the target pressure, the target shape and the stiffness of the filler.

\paragraph{Discrete correction}
The continuum solution assumes that the filler fills every chamber. We seed the particles on columns that cross each chamber from one layer to the other, with the end particles at the contact distance $\bar{r}$ from both layers, so that the filler presses on both layers from the first step. Still, the particles cannot fill the space within $\bar{r}$ of the shell or the narrow wedges along the seams. Once the simulation starts, the filler expands into this space and loses part of its pressure, and since the filler is very soft, this loss is of the order of the target itself. The shell then feels less than $p^\star$ and moves. Since this space lies along every wall and seam of a chamber, the loss mainly lowers the pressure of the chamber as a whole. We therefore correct the pressure of each chamber $k$ by $\Delta p_k$, so that every particle $q$ at height $y_q$ takes the rest state
\begin{equation}\label{eq:site}
  \mat{F}_q = J_q^{1/3}\,\mat{I}, \qquad J_q = J^\star\big(p^\star(y_q)+\Delta p_k\big), \qquad V^0_q = v_q / J_q .
\end{equation}
Here, $V^0_q$ is the rest volume of the particle and $v_q$ the volume it occupies in its column. With this, the rest state $\theta$ of Eq.~\eqref{eq:theta} is fixed by the corrections $\Delta p$, and Eq.~\eqref{eq:inverse} becomes a problem in the corrections alone,
\begin{equation}\label{eq:residual}
\begin{gathered}
  \min_{\Delta p}\; \sum_k e_k(\Delta p_k)^2 \quad\text{s.t.}\quad p^\star(y_q)+\Delta p_k < p_0 \;\;\forall q,\\
  e_k(\Delta p_k) = \frac{1}{|\partial\mathcal{V}_k|}\int_{\partial\mathcal{V}_k}\!\big(p - p^\star(y)\big)\,dA \approx \frac{1}{|\mathcal{B}_k|}\sum_{q\in\mathcal{B}_k}\big(p_q - p^\star(y_q)\big).
\end{gathered}
\end{equation}
Here, $e_k$ is the net pressure residual of chamber $k$, i.e., the net force per unit area that the filler exerts on the boundary $\partial\mathcal{V}_k$ beyond the target pressure, under which $\vec{x}^\star$ is in equilibrium. Driving $e_k$ to zero therefore lets the shell keep its shape when released. We evaluate the integral at the boundary particles $\mathcal{B}_k$, i.e., the particles next to the shell, where $p_q$ is the pressure of particle $q$ in the equilibrium of Eq.~\eqref{eq:held} below. The particles are seeded at a uniform spacing, so each covers the same share of the boundary, and the integral becomes their sum. The constraint keeps the rest state of every particle $q$ elastic, as in the continuum solution.

\paragraph{Solver}
Evaluating $e_k$ requires the equilibrium of the filler for given corrections. With the shell held at $\vec{x}^\star$, the first constraint of Eq.~\eqref{eq:inverse} drops out, and the second becomes a problem for the filler alone,
\begin{equation}\label{eq:held}
  \nabla\!\cdot\bm{\sigma}(\vec{x}_p,\Delta p) + \rho\,\vec{g} = \vec{0} \quad \text{s.t.} \quad \vec{x} = \vec{x}^\star .
\end{equation}
Here, the unknowns are the positions $\vec{x}_p$ of the particles, $\bm{\sigma}(\vec{x}_p,\Delta p)$ is the stress of the filler with the rest state of Eq.~\eqref{eq:site}, and the constraint holds the shell at $\vec{x}^\star$ as a Dirichlet boundary. We solve Eq.~\eqref{eq:held} by dynamic relaxation, i.e., we run $N$ time steps of \autoref{alg:step} with the shell held and scale the velocities by a damping factor $\gamma<1$ after every step, so that the filler comes to rest. Since the shell does not move, the chambers do not interact, and Eq.~\eqref{eq:residual} splits into one scalar equation $e_k(\Delta p_k)=0$ per chamber. A relaxation gives no derivative of $e_k$, but $e_k$ grows with $\Delta p_k$, so we solve each equation by the secant method, i.e., Newton's method with the derivative replaced by the slope through the last two evaluations,
\begin{equation}\label{eq:secant}
  \Delta p^{i+1}_k = \Delta p^i_k - \frac{e^i_k}{a^i_k}, \qquad a^i_k = \frac{e^i_k - e^{i-1}_k}{\Delta p^i_k - \Delta p^{i-1}_k} .
\end{equation}
Here, $i$ counts the relaxations, $e^i_k = e_k(\Delta p^i_k)$, and $a^i_k$ is the slope. We start from the continuum solution $\Delta p^0_k=0$ with the slope $a^0_k=1$, because in the continuum the pressure of the filler rises one for one with the correction (Eq.~\eqref{eq:site}). Since a relaxation carries noise, we bound the slope around this value, and a correction that would leave the yield surface is clamped at its bound. All chambers are relaxed in the same simulation, and we stop when $\max_k |e^i_k| < \epsilon_I\,\tilde{p}^\star$, which takes a few relaxations (\autoref{alg:init}).

\begin{algorithm}[t]
  \caption{Sag-free initialization of a filled garment}\label{alg:init}
  \small
  \KwIn{sewing pattern, target pressure $\tilde{p}^\star$, tolerances $\epsilon_F, \epsilon_I$}
  \KwOut{target shape $\vec{x}^\star$, rest state $\theta$ of the filler}
  \tcp{forward problem (Eq.~\eqref{eq:forward}), $\tilde{p}^\star$ and $g$ ramped up first}
  $\vec{x}^0 \leftarrow$ slightly domed pattern\;
  \Repeat{$r_F < \epsilon_F\, \tilde{p}^\star$}{
    $\vec{x}^{j+1} \leftarrow \arg\min\limits_{\vec{x}}\, \tfrac{1}{2h^2}\norm{\vec{x}-\vec{x}^j}^2_{\mat{M}} + E(\vec{x}) - \Pi(\vec{x})$ \tcp*[r]{Eq.~\eqref{eq:proximal}}
    \quad subject to $d_i(\vec{x})\ge\delta$, $i\in\mathcal{C}$\;
  }
  $\vec{x}^\star \leftarrow \vec{x}^{j+1}$\;
  \tcp{inverse problem (Eq.~\eqref{eq:residual})}
  seed the particles $q$ with volumes $v_q$, $\Delta p^0_k \leftarrow 0$, $a^0_k \leftarrow 1$\;
  \For{$i = 0, 1, \dots$}{
    $J_q \leftarrow J^\star\big(p^\star(y_q)+\Delta p^i_k\big)$, $\mat{F}_q \leftarrow J_q^{1/3}\mat{I}$, $V^0_q \leftarrow v_q/J_q$, $J_{p,q} \leftarrow 1$\;
    \For(\tcp*[f]{Eq.~\eqref{eq:held}}){$n = 1,\dots,N$}{
      time step of \autoref{alg:step} with $\vec{x} \equiv \vec{x}^\star$, then $\vec{v} \leftarrow \gamma\,\vec{v}$\;
    }
    $e^i_k \leftarrow \frac{1}{|\mathcal{B}_k|}\sum_{q\in\mathcal{B}_k}\big(p_q - p^\star(y_q)\big)$\;
    \lIf{$\max_k |e^i_k| < \epsilon_I\, \tilde{p}^\star$}{\textbf{break}}
    $\Delta p^{i+1}_k \leftarrow \min\big(\Delta p^i_k - e^i_k/a^i_k,\; p_0-\max_q p^\star(y_q)\big)$ \tcp*[r]{Eq.~\eqref{eq:secant}}
  }
\end{algorithm}

As in sag-free initialization, the result is verified by starting the simulation, i.e., the shell is released with no pressure applied, and the garment should keep its target shape. The corrections account for the room left to the filler, which depends on the contact reach, the particle spacing and the grid. Simulated with the same discretization as the inverse problem, the target shape with its gathered seams and the filler particles with their rest state therefore form a simulation-ready asset. We validate the forward and the inverse problem on a down coat in \autoref{sec:results_init}.

%% file: implementation.tex
\section{Implementation}\label{sec:implementation}
We implement our pipeline in C++ and CUDA, running on one single GPU. We use double precision unless stated otherwise. We run all experiments on a workstation with an AMD Ryzen Threadripper PRO 5975WX CPU and an NVIDIA RTX 6000 Ada GPU. Each sweep of \autoref{alg:step} solves the two subproblems in turn. The garment subproblem (Eq.~\eqref{eq:shellstep}, line~\ref{alg:line_garment} of \autoref{alg:step}) is an implicit step of the hyperelastic shell with augmented Lagrangian contact~\cite{zheng2025barrierfree} (\autoref{sec:bg_al}). The solver's outer loop updates the multipliers $\lambda_i$, advances the intersection-free state $\vec{x}$ toward $\hat{\vec{x}}$ as far as CCD allows and adds the blocking pairs to the active set. Its inner loop minimizes $\mathcal{L}_A$ by Newton's method with PCG as the linear solver. The filler subproblem (Eq.~\eqref{eq:fillerstep}, line~\ref{alg:line_filler}) is the implicit step of MPM Lite~\cite{feng2026mpmlite} (\autoref{sec:bg_mpm}) on the grid velocities $\vec{v}$. We solve it by Newton's method with a backtracking line search, and each Newton step by a matrix-free PCG with a block Jacobi preconditioner, since the cells carry the stretch references $\mat{S}_c$ and no particle enters the solve. In the rest of this section, we detail two strategies specific to our coupled system, a preconditioner for the seams of the garment and an adaptive grid for the filler.

\begin{figure}[t]
    \centering
    \includegraphics[width=\columnwidth]{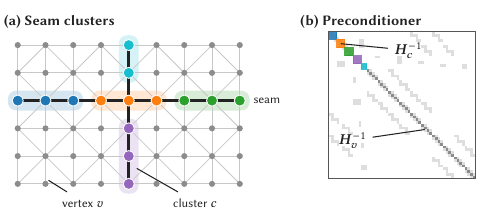}
    \caption{\textbf{Seam-clustered preconditioner.}~~(a) The vertices along the seams (thick) are split into small clusters $c$, one color each, and every other vertex $v$ stands alone. (b) The preconditioner of Eq.~\eqref{eq:mas} with the rows of the clusters first. It inverts each cluster's block $\mat{H}_c$ exactly and the $3\times3$ block $\mat{H}_v$ of every other vertex. The pattern of the system matrix $\mat{H}$ is light gray.}\label{fig:mas}
    \Description{}
\end{figure}

\begin{figure}[t]
    \centering
    \includegraphics[width=\columnwidth]{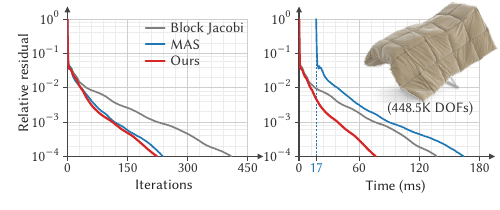}
    \caption{\textbf{Preconditioners on one garment solve.}~~A king-size quilt draped over a drying rack (0.5\,s after the drop). The linear system of the garment in this case has 448.5K DOFs. It is solved with block Jacobi, the multilevel additive Schwarz preconditioner (MAS) of Wu et al.~\shortcite{wu2022mas} over the whole cloth, and our clusters on the seams. Left, the relative residual over the iterations. Right, over the time on the GPU, including each preconditioner's numeric build.}\label{fig:precond}
    \Description{}
\end{figure}

\paragraph{Seam-clustered preconditioner}
The PCG of the garment subproblem works on the system matrix $\mat{H}$ of each Newton step. With the common block Jacobi preconditioner, which inverts the $3\times3$ diagonal block $\mat{H}_v$ of each vertex $v$ alone, the slowest modes are not long waves of the cloth but short chains along the seams. A gather edge of Eq.~\eqref{eq:seamspring} has the stiffness $k_g/\bar{\ell}_e$, about two orders of magnitude above a membrane edge, so the vertices along a seam are coupled far more strongly to each other than to the rest of the cloth. We therefore adopt the multilevel additive Schwarz (MAS) preconditioner of Wu et al.~\shortcite{wu2022mas} on the seams only (\autoref{fig:mas}),
\begin{equation}\label{eq:mas}
  \mat{H}^{-1} \approx \sum_c \mat{R}_c^{\top}\mat{H}_c^{-1}\mat{R}_c + \sum_{v} \mat{R}_v^{\top}\mat{H}_v^{-1}\mat{R}_v, \qquad \mat{H}_c = \mat{R}_c\mat{H}\mat{R}_c^{\top}.
\end{equation}
Here, the first sum runs over small clusters $c$ of seam vertices, the second over the vertices in no cluster, and $\mat{R}_c$ and $\mat{R}_v$ restrict a vector to the rows of a cluster or a vertex. Intuitively, each cluster solves a piece of a seam exactly, and the rest of the cloth keeps block Jacobi. Since the seams are fixed by the pattern, we partition the seam vertices once with METIS~\cite{karypis1998metis}, weighting the gather edges heavily so that the cuts avoid them. The clusters are disjoint, so applying Eq.~\eqref{eq:mas} costs one small dense product per cluster. We invert each $\mat{H}_c$ at every Newton step and store the inverses in single precision. Unlike Wu et al., we use one level, because a coarse space of cluster translations sees a stretched seam between two clusters as a rigid jump and saved few iterations in our tests. The clusters cover 2.6\,\% of the cloth's vertices. They cost no more time per iteration than block Jacobi. \autoref{fig:precond} shows one time step of a quilt draped over a drying rack. Block Jacobi reaches a relative residual of $10^{-4}$ in 141\,ms. Our preconditioner takes 82\,ms. MAS over the whole cloth takes 170\,ms, including 17\,ms to build the preconditioner. We also compare the solves of the hardest time step of the fiber-filled bean bag of \autoref{fig:beanbag}~(a). There, our preconditioner makes the linear solves up to $2.1\times$ faster than block Jacobi, including its build.

\begin{figure}[t]
    \centering
    \includegraphics[width=\columnwidth]{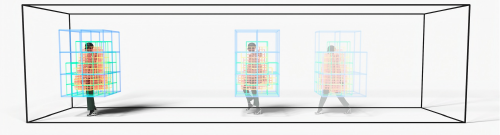}
    \caption{\textbf{Adaptive grid.}~~The filler grid of the long coat's fashion show over the whole runway, three moments of the walk out in one frame: early in the walk (faint), halfway down the runway (half transparent) and the far end (solid). The dark frame is the bounding box of the whole scene. Every tile is drawn as a wire box colored by its level. Each tile holds $8 \times 8 \times 8$ cells, so the finer levels are far denser than the boxes suggest. The grid is rebuilt every step. It resolves only the thin layer that the filler occupies, and the rest of the runway holds no grid at all.}\label{fig:coat_grid}
    \Description{}
\end{figure}

\paragraph{Adaptive grid for the MPM system}
A garment can move through a large space, e.g., a quilt dropped onto a bed or a down coat on an avatar walking a fashion show, while its filler occupies only a thin layer of it. We therefore store the filler grid as a sparse octree of tiles in the manner of Cirrus~\cite{wang2025cirrus}, refined where particles are present. Tiles are created where particles arrive and removed where they leave, so the grid has no bounding box (\autoref{fig:coat_grid}). Since MPM Lite treats the grid as a finite element mesh, we constrain the velocity of each hanging node at a level interface to the mean of its coarse neighbors, so that the solve remains consistent across levels.

%% file: experiments.tex
\section{Results}\label{sec:results}
We evaluate our method on a range of filled garments, i.e., quilts, pillows, down coats and a dressed bed, which differ in their seams, their filler and their motion. \autoref{tab:perf} lists the size, the material parameters and the sag-free initialization of each garment, \autoref{tab:stats} the simulation statistics, and \autoref{tab:params} the meaning of each parameter. We first ablate the terms of our filler model and evaluate the initialization (\autoref{sec:results_ablation}). Then, we compare our coupling with other methods (\autoref{sec:results_compare}). Finally, we show more results on the scenes above (\autoref{sec:results_more}). Please see the supplemental video for the animations.

\begin{table*}
  \caption{\textbf{Scenes and materials.}~~Garment vertices (\#v) and faces (\#f), filler particles (\#p) and the material parameters of \autoref{tab:params}, and the sag-free initialization of each garment, i.e., the relative tolerances $\epsilon_F$ and $\epsilon_I$ of the forward and the inverse problem in \autoref{alg:init} and their wall times (s).}\label{tab:perf}
  \footnotesize
  \setlength{\tabcolsep}{2.6pt}
  \centering
  \begin{tabular}{l|rrr|rrrrrrr|rrrrrrr|rrrr}
    \hline
    & \multicolumn{3}{c|}{Asset size} & \multicolumn{7}{c|}{Garment} & \multicolumn{7}{c|}{Filler} & \multicolumn{4}{c}{Sag-free init.}\\
    \multicolumn{1}{c|}{Scene} & \#v & \#f & \#p & $\mu_m$ & $\nu$ & $k_b$ & $k_g$ & $g$ & $\rho_A$ & $\tilde{p}^\star$ & $\rho_0$ & $k_p$ & $k_t$ & $\mu_0$ & $p_0$ & $\chi$ & $\tau_{\text{air}}$ & $\epsilon_F$ & $\epsilon_I$ & forward (s) & inverse (s)\\
    \hline
    Figs.~\ref{fig:teaser}, \ref{fig:scenes}, bed quilt & 149.5K & 304.4K & 259.4K & 1,000 & 0.3 & 3.3e-7 & 1,000 & 0.1 & 0.04 & 4 & 2.88 & 20 & 0.2 & 20 & 12 & 1 & 1.5 & 0.01 & 0.05 & 117 & 96\\
    Figs.~\ref{fig:teaser}, \ref{fig:scenes}, long pillow & 10.9K & 21.8K & 54.3K & 300 & 0.3 & 1.0e-6 & -- & 0 & 0.04 & 10 & 2.88 & 200 & 0.2 & 200 & 100 & 1 & 1.5 & 0.01 & 0.05 & 2 & 18\\
    Figs.~\ref{fig:teaser}, \ref{fig:scenes}, letter pillows (total) & 30.4K & 61.6K & 130.4K & 60 & 0.3 & 5.0e-7 & 1,000 & 0.08 & 0.04 & 10--20 & 2.88 & 200 & 0.2 & 200 & 100 & 1 & 1.5 & 0.01 & 0.05 & 37 & 108\\
    \rowcolor{rowgray}Fig.~\ref{fig:beanbag}, bean bag & 72.4K & 144.9K & 53.4K & 600 & 0.3 & 2.0e-6 & 1,000 & 0 & 0.18 & 30 & 2.88 & 20 & 0.2 & 20 & 12 & 1 & 1.5 & 0.01 & -- & 10 & --\\
    Figs.~\ref{fig:newton_scaling}--\ref{fig:newton_pies}, quilt on a ball & 42.4K & 87.6K & 148.2K & 500 & 0.3 & 2.0e-7 & 1,000 & 0.04 & 0.04 & 2 & 2.88 & 20 & 0.2 & 20 & 12 & 1 & 1.5 & 0.01 & 0.02 & 49 & 60\\
    \rowcolor{rowgray}Fig.~\ref{fig:line}, quilt on a clothesline & 55.3K & 113.2K & 66.9K & 500 & 0.3 & 2.0e-7 & 1,000 & 0.04 & 0.04 & 10 & 20 & 20 & 0.2 & 20 & 18 & 1 & 1.5 & 0.01 & 0.05 & 13 & 36\\
    Fig.~\ref{fig:rack}a, quilt on a rack (1\,Pa) & 149.5K & 304.4K & 96.3K & 500 & 0.3 & 2.0e-7 & 1,000 & 0.035 & 0.04 & 1 & 2.88 & 20 & 0.2 & 20 & 12 & 1 & 1.5 & 0.01 & 0.05 & 309 & 84\\
    Fig.~\ref{fig:rack}b, quilt on a rack (2\,Pa) & 149.5K & 304.4K & 232.9K & 500 & 0.3 & 2.0e-7 & 1,000 & 0.04 & 0.04 & 2 & 2.88 & 20 & 0.2 & 20 & 12 & 1 & 1.5 & 0.01 & 0.05 & 216 & 114\\
    Fig.~\ref{fig:rack}c, quilt on a rack (4\,Pa) & 149.5K & 304.4K & 347.7K & 500 & 0.3 & 2.0e-7 & 1,000 & 0.05 & 0.04 & 4 & 2.88 & 20 & 0.2 & 20 & 12 & 1 & 1.5 & 0.01 & 0.05 & 135 & 87\\
    Fig.~\ref{fig:rack}d, quilt on a rack (6\,Pa) & 149.5K & 304.4K & 395.9K & 500 & 0.3 & 2.0e-7 & 1,000 & 0.05 & 0.04 & 6 & 2.88 & 20 & 0.2 & 20 & 12 & 1 & 1.5 & 0.01 & 0.05 & 111 & 102\\
    \rowcolor{rowgray}Fig.~\ref{fig:fold}a, thin quilt folded & 38.9K & 80.6K & 21.4K & 250 & 0.3 & 2.0e-7 & 1,000 & 0.05 & 0.04 & 1.5 & 2.88 & 20 & 0.2 & 20 & 12 & 1 & 1.5 & 0.01 & 0.05 & 16 & 45\\
    \rowcolor{rowgray}Fig.~\ref{fig:fold}b, thick quilt folded & 38.9K & 80.6K & 34.0K & 250 & 0.3 & 2.0e-7 & 1,000 & 0.075 & 0.04 & 2.5 & 2.88 & 20 & 0.2 & 20 & 12 & 1 & 1.5 & 0.01 & 0.05 & 12 & 36\\
    Fig.~\ref{fig:pillows}, letters in a basket (total) & 122.1K & 245.8K & 240.6K & 1,000 & 0.3 & 1.0e-5 & 1,000 & 0.15 & 0.04 & 40 & 2.88 & 10 & 0.1 & 10 & 75 & 1 & 1.5 & 0.01 & 0.05 & 64 & 192\\
    \rowcolor{rowgray}Fig.~\ref{fig:coat_a}, short down coat & 98.1K & 199.3K & 140.1K & 125 & 0.3 & 1.0e-7 & 1,000 & 0.17 & 0.04 & 10 & 2.88 & 5 & 0.05 & 20 & 30 & 1 & 1.5 & 0.01 & 0.05 & 29 & 72\\
    \rowcolor{rowgray}Fig.~\ref{fig:coat_b}, long down coat & 117.6K & 241.5K & 68.2K & 125 & 0.3 & 1.0e-7 & 1,000 & 0.10 & 0.04 & 5 & 2.88 & 5 & 0.05 & 20 & 30 & 1 & 1.5 & 0.01 & 0.05 & 107 & 78\\
    \hline
  \end{tabular}
\end{table*}

\begin{table*}
  \caption{\textbf{Simulation statistics.}~~The scene size, i.e., the largest side of the bounding box of the scene over the simulation (m), the fine grid resolution $\Delta x$ (mm), the grid DOFs and the time step $h$ (ms); the tolerances $\epsilon_x$ (\textmu m), $\epsilon_{\text{p}}$ and $\epsilon_{\text{d}}$ of Eq.~\eqref{eq:stop}, the relative residual of PCG, and the contact termination $\epsilon$ of the outer step of Zheng et al.~\shortcite{zheng2025barrierfree}; the wall time per step (ms) split into the garment subproblems, the filler subproblems and the rest (Misc); per step the ADMM sweeps, the Newton iterations (\#NT) and total PCG iterations (\#PCG) of the garment subproblems and the Newton iterations of the filler subproblems. The statistics are averaged over the time steps of the sequence.}\label{tab:stats}
  \footnotesize
  \setlength{\tabcolsep}{2.6pt}
  \centering
  \begin{tabular}{l|rrrr|rrrrr|rrrr|rrrr}
    \hline
    & \multicolumn{4}{c|}{Scene size, grid and step} & \multicolumn{5}{c|}{Tolerances} & \multicolumn{4}{c|}{Time per step (ms)} & & \multicolumn{2}{c}{Garment} & \multicolumn{1}{c}{Filler}\\
    \multicolumn{1}{c|}{Scene} & size (m) & $\Delta x$ (mm) & DOFs & $h$ (ms) & $\epsilon_x$ (\textmu m) & $\epsilon_{\text{p}}$ & $\epsilon_{\text{d}}$ & PCG & $\epsilon$ & total & garment & filler & Misc & \#sweeps & \#NT & \#PCG & \#NT\\
    \hline
    Figs.~\ref{fig:teaser}, \ref{fig:scenes}, dressed bed & 3.69 & 10 & 408.2K & 1 & 1.0 & 0.1 & 0.2 & 1.0e-5 & 1.0e-3 & 3,789 & 3,354 & 386 & 49 & 11.2 & 92.3 & 6,289 & 33.0\\
    \rowcolor{rowgray}Fig.~\ref{fig:beanbag}, bean bag & 1.79 & 20 & 54.6K & 1 & 0.30 & 0.02 & 0.1 & 1.0e-5 & 1.0e-3 & 1,118 & 823 & 226 & 69 & 7.9 & 19.8 & 3,741 & 26.4\\
    Figs.~\ref{fig:newton_scaling}--\ref{fig:newton_pies}, quilt on a ball & 1.14 & 8 & 113.2K & 0.5 & 0.15 & 0.05 & 0.05 & 1.0e-7 & 1.0e-3 & 332 & 183 & 125 & 24 & 12.5 & 15.6 & 2,226 & 14.5\\
    \rowcolor{rowgray}Fig.~\ref{fig:line}, quilt on a clothesline & 2.00 & 10 & 114.2K & 0.5 & 1.0 & 0.1 & 0.2 & 1.0e-5 & 1.0e-3 & 155 & 97 & 42 & 16 & 3.0 & 7.6 & 687 & 9.9\\
    Fig.~\ref{fig:rack}a, quilt on a rack (1\,Pa) & 2.51 & 10 & 234.1K & 0.5 & 1.0 & 0.1 & 0.2 & 1.0e-5 & 1.0e-3 & 593 & 431 & 114 & 48 & 5.8 & 12.1 & 696 & 17.2\\
    Fig.~\ref{fig:rack}b, quilt on a rack (2\,Pa) & 2.48 & 10 & 372.7K & 0.5 & 1.0 & 0.1 & 0.2 & 1.0e-5 & 1.0e-3 & 761 & 493 & 188 & 80 & 5.8 & 12.4 & 753 & 16.8\\
    Fig.~\ref{fig:rack}c, quilt on a rack (4\,Pa) & 2.42 & 10 & 500.0K & 0.5 & 1.0 & 0.1 & 0.2 & 1.0e-5 & 1.0e-3 & 880 & 524 & 258 & 98 & 5.7 & 12.6 & 800 & 16.5\\
    Fig.~\ref{fig:rack}d, quilt on a rack (6\,Pa) & 2.56 & 10 & 554.8K & 0.5 & 1.0 & 0.1 & 0.2 & 1.0e-5 & 1.0e-3 & 1,023 & 589 & 318 & 116 & 6.7 & 13.8 & 905 & 18.6\\
    \rowcolor{rowgray}Fig.~\ref{fig:fold}a, thin quilt folded & 2.47 & 20 & 48.4K & 1 & 1.0 & 0.2 & 0.5 & 1.0e-4 & 1.0e-2 & 87 & 60 & 18 & 9 & 2.3 & 9.4 & 282 & 12.8\\
    \rowcolor{rowgray}Fig.~\ref{fig:fold}b, thick quilt folded & 2.42 & 20 & 73.5K & 1 & 1.0 & 0.2 & 0.5 & 1.0e-4 & 1.0e-2 & 79 & 43 & 25 & 11 & 2.3 & 8.0 & 148 & 12.9\\
    Fig.~\ref{fig:pillows}, letters in a basket & 1.94 & 10 & 82.2K & 1 & 1.0 & 0.1 & 0.2 & 1.0e-5 & 1.0e-3 & 1,718 & 1,406 & 254 & 58 & 15.2 & 28.0 & 3,653 & 54.4\\
    \rowcolor{rowgray}Fig.~\ref{fig:coat_a}, short down coat & 8.53 & 8 & 100.7K & 1 & 1.0 & 0.4 & 0.2 & 1.0e-5 & 1.0e-3 & 1,132 & 921 & 148 & 63 & 16.2 & 49.8 & 4,881 & 40.4\\
    \rowcolor{rowgray}Fig.~\ref{fig:coat_b}, long down coat & 8.54 & 8 & 77.8K & 1 & 1.0 & 0.8 & 0.2 & 1.0e-5 & 1.0e-3 & 822 & 734 & 52 & 36 & 4.7 & 19.3 & 2,811 & 20.1\\
    \hline
  \end{tabular}
\end{table*}

\begin{table}
  \caption{\textbf{Material parameters.}~~We list the material parameters of the garment (left) and the filler (right) used in our pipeline, each with its unit and a brief explanation.}\label{tab:params}
  \footnotesize
  \setlength{\tabcolsep}{2pt}
  \begin{tabular*}{\columnwidth}{@{\extracolsep{\fill}}l l l l l l@{}}
    \toprule
    & Unit & Explanation & & Unit & Explanation\\
    \midrule
    $\mu_m$ & N/m & membrane Lam\'e parameter & $\rho_0$ & kg/m$^3$ & filler density at rest\\
    $\nu$ & -- & Poisson ratio & $k_p$ & Pa & compression stiffness\\
    $k_b$ & J & bending stiffness & $k_t$ & Pa & tension stiffness\\
    $k_g$ & N & gather stiffness & $\mu_0$ & Pa & shear modulus\\
    $g$ & -- & seam gather & $p_0$ & Pa & initial yield pressure\\
    $\rho_A$ & kg/m$^2$ & fabric areal density & $\chi$ & -- & hardening fraction\\
    $\tilde{p}^\star$ & Pa & target pressure setting & $\tau_{\text{air}}$ & s & re-loft time\\
    \bottomrule
  \end{tabular*}
\end{table}

\subsection{Ablation study}\label{sec:results_ablation}
\begin{figure*}
    \centering
    \includegraphics[width=\textwidth]{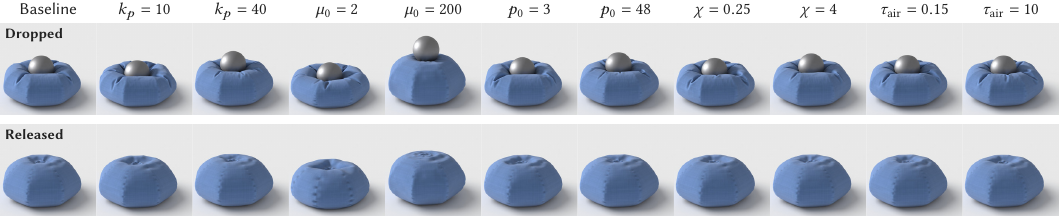}\\[4pt]
    \includegraphics[width=\textwidth]{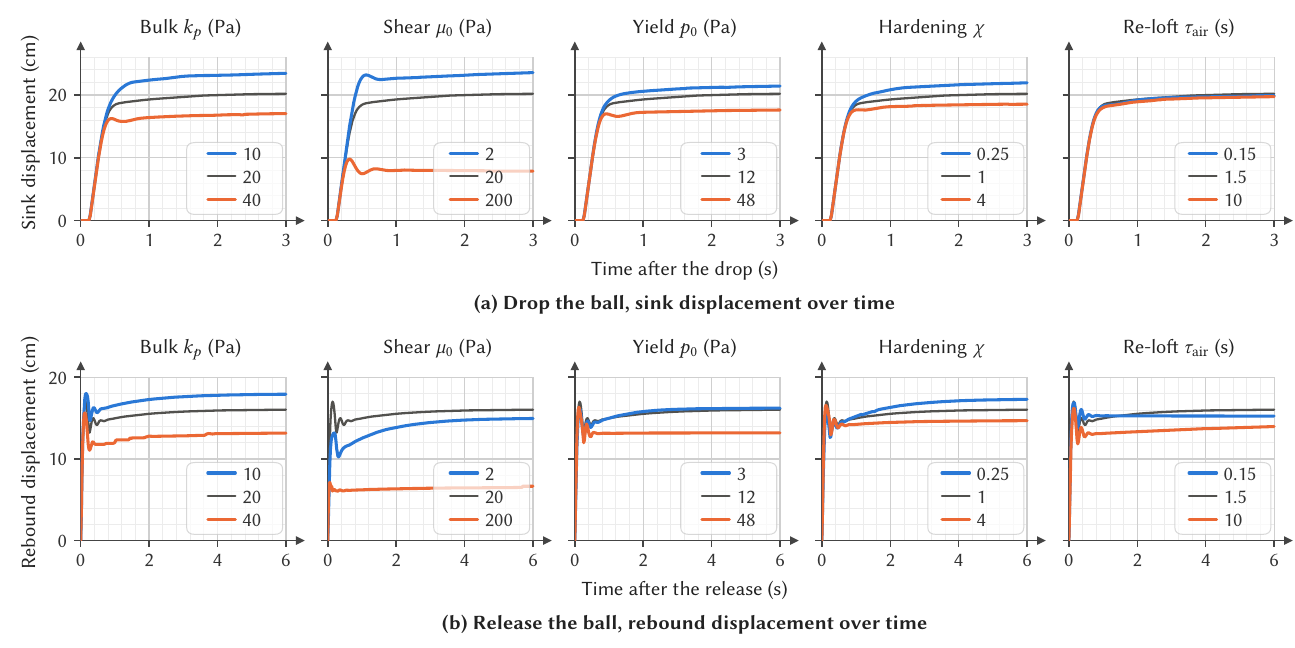}
    \caption{\textbf{Ablation of the filler model.}~~A ball is dropped onto a cushion and removed once it rests. Each column varies one parameter around the baseline, as listed above it ($k_p$, $\mu_0$ and $p_0$ in pascals, $\tau_{\text{air}}$ in seconds). The renders show the cushion with the ball at rest (dropped) and at the end (released). To show the subtle dynamics of the sequence, we also plot the displacement of the top of the cushion's surface over time, i.e., (a) its sink under the ball and (b) its rebound after the removal, counted from where the ball held the surface. The baseline is drawn in gray.}\label{fig:filler_ablation}
    \Description{}
\end{figure*}

\paragraph{Filler model}\label{sec:results_filler}
To isolate each term of the filler model, we drop a heavy ball onto a round cushion, let it come to rest and then remove it. Around a baseline, we lower and raise one parameter at a time. \autoref{fig:filler_ablation} shows the cushion under the ball and after the removal, together with the sink and the rebound of its top over time. The two stages test different parts of the model. Under the ball, the sink measures how stiff the filler is. After the removal, the dent that remains measures how much of the deformation was plastic, and the rebound curve shows how fast the filler re-lofts.

First, the shear modulus $\mu_0$ decides most how deep the ball sinks and how much of the dent remains, since the ball pushes the filler aside more than it compresses it. The bulk stiffness $k_p$ acts in the same direction but less. Second, a low yield pressure $p_0$ or a low hardening $\chi$ lets the filler compact, so the ball sinks deeper and the dent recovers more slowly, while a high yield pressure keeps the filler elastic. Finally, the re-loft time $\tau_{\text{air}}$ leaves the sink unchanged and sets how fast the dent closes once the ball is gone. Together, these parameters complete our fiber filler, which we believe captures the soft, compacting and slowly re-lofting response of down and fiber fillings. \autoref{tab:cushion} lists the parameters of the baseline. This scene runs at about 0.26\,s per time step of $h=1$\,ms.

\begin{table*}
  \caption{\textbf{Baseline of the filler ablation.}~~The parameters are those of \autoref{tab:params}. The grid adapts to the filler, so its DOFs change over time, and we give their average.}\label{tab:cushion}
  \small
  \setlength{\tabcolsep}{4pt}
  \centering
  \begin{tabular}{rrr|rrrrrr|rrrrrrr|rrr}
    \hline
    \multicolumn{3}{c|}{Size} & \multicolumn{6}{c|}{Garment} & \multicolumn{7}{c|}{Filler} & \multicolumn{3}{c}{Grid and step}\\
    \#v & \#f & \#p & $\mu_m$ & $\nu$ & $k_b$ & $k_g$ & $g$ & $\rho_A$ & $\rho_0$ & $k_p$ & $k_t$ & $\mu_0$ & $p_0$ & $\chi$ & $\tau_{\text{air}}$ & $\Delta x$ (mm) & DOFs & $h$ (ms)\\
    \hline
    39.4K & 78.8K & 63.4K & 600 & 0.3 & 2.0e-6 & 1000 & 0 & 0.08 & 2.88 & 20 & 0.2 & 20 & 12 & 1 & 1.5 & 10 & $\approx$200K & 1\\
    \hline
  \end{tabular}
\end{table*}

\begin{figure*}[p]
    \centering
    \includegraphics{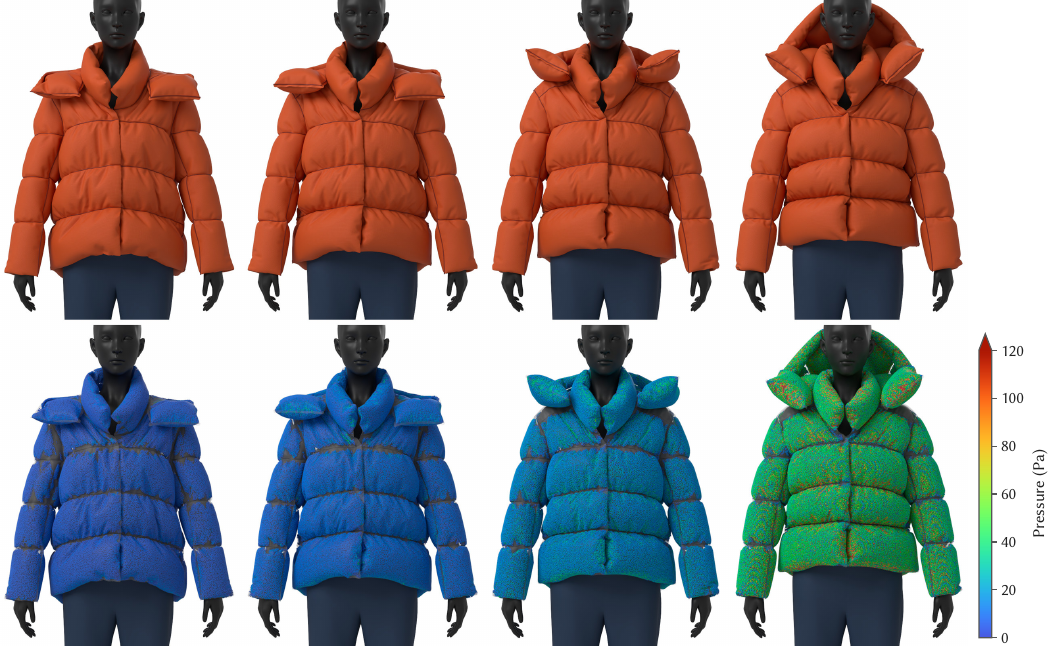}
    \caption{\textbf{Initialization of a down coat.}~~A down coat of 38 chambers on a character, initialized from its sewing pattern at a target pressure of 5, 10, 20 and 60\,Pa, from left to right. Top, the target shapes of the forward problem. As the target rises, the chambers plump up and the seams pinch deeper between them. The collar and the hood, which lie folded on the shoulders at low pressure, stand up as their chambers fill, until the hood rises around the head at 60\,Pa. Bottom, the filler of the inverse problem seen through the shell, with the particles colored by pressure. The filler fills every chamber and leaves gaps along the seams, and its pressure rises with the target. We use a finest grid spacing of 4\,mm for the MPM system.}\label{fig:coat_init}
    \Description{}
\end{figure*}

\paragraph{Experiments on initialization}\label{sec:results_init}
A composite fabric is modeled from its sewing pattern by the forward and the inverse problem of \autoref{sec:init}. We demonstrate both with the following experiments. \autoref{fig:coat_init} shows the initialization on a down coat of 38 chambers on a character. We first solve the forward problem at target pressures of 5, 10, 20 and 60\,Pa (\autoref{fig:coat_init}, top). As the target rises, the chambers plump up, the seams pinch deeper between them, and the hem flares out. The collar and the hood, which lie folded on the shoulders at low pressure, stand up as their chambers fill, until the hood rises around the head at 60\,Pa. Then, we solve the inverse problem for the rest state of the filler in each target shape (\autoref{fig:coat_init}, bottom). The filler fills every chamber and leaves gaps along the seams, where the two layers of the shell meet, and its pressure rises with the target. With a target of 10\,Pa, the inverse problem seeds 498k particles. We use a finest grid spacing of 4\,mm in all of these experiments.

\begin{figure*}[p]
    \centering
    \includegraphics[width=\textwidth]{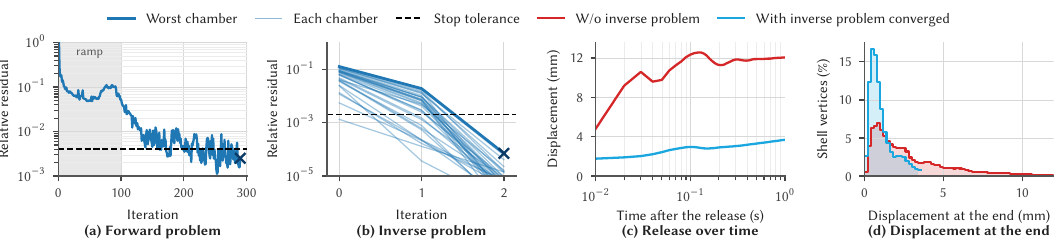}
    \caption{\textbf{Convergence of the initialization.}~~The down coat of \autoref{fig:coat_verify} at a target of 10\,Pa. (a) The forward problem: the residual of the shell per proximal iteration, relative to the target pressure. The pressure and the gather ramp up over the shaded iterations, the dashed line is the stop tolerance, and the cross marks the exit. (b) The inverse problem: the net pressure residual of every chamber (thin) and of the worst chamber (thick) per secant iteration, from the continuum solution at iteration 0. The run exits at the cross. (c) The displacement of the shell from the target shape over a release of one second, with the inverse problem converged (cyan) and without the inverse problem (red). (d) The distribution of the displacement over the shell at the end of each release, in bins of 0.2\,mm. With the inverse problem converged, the release confirms that the shell sags by less than 3.7\,mm, while without it the shell sags by up to 12.1\,mm. The sag that remains with the inverse problem is below the finest grid spacing of 4\,mm, which indicates that the effect of the inverse problem also depends on the grid resolution.}\label{fig:init_exp}
    \Description{}
\end{figure*}

\begin{figure}
    \centering
    \includegraphics[width=\columnwidth]{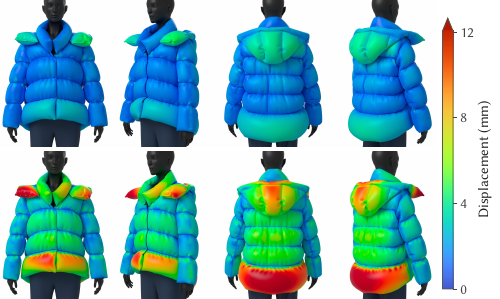}
    \caption{\textbf{Verification on the down coat.}~~The displacement of the shell from the target shape after the release of \autoref{fig:init_exp}, at a target of 10\,Pa, in four views. Top, with the rest state of the inverse problem. Bottom, without the inverse problem.}\label{fig:coat_verify}
    \Description{}
\end{figure}

\autoref{fig:init_exp} follows \autoref{alg:init} on this coat at a target of 10\,Pa. The forward problem ramps the pressure and the gather up over the first 100 proximal iterations. Its residual falls below the tolerance of $0.4$ percent of the target after 290 iterations (\autoref{fig:init_exp}a). The inverse problem starts from the continuum solution, and a few secant iterations bring the pressure of every chamber below the tolerance ($<0.2$\,\%), marked by the dashed line in \autoref{fig:init_exp}b. To verify that the forward and the inverse problem together turn the sewing pattern into a simulation-ready asset, we release the coat under gravity. Released for one second, the shell with the converged rest state moves by 1.1\,mm on average, the shell vertices stay within 3.7\,mm of the target shape, and the chamber volumes change by 2 percent. Without the inverse problem, the coat starts from the same target shape with its filler seeded at the rest loft, i.e., stress-free as in the naive initialization of \autoref{sec:init}. It exerts no pressure on the shell. The shell vertices then sag by up to 12.1\,mm, and the chambers lose 12 percent of their volume (\autoref{fig:init_exp}c, d, and \autoref{fig:coat_verify}).

\subsection{Comparison}\label{sec:results_compare}
\begin{figure}
    \centering
    \includegraphics[width=\linewidth]{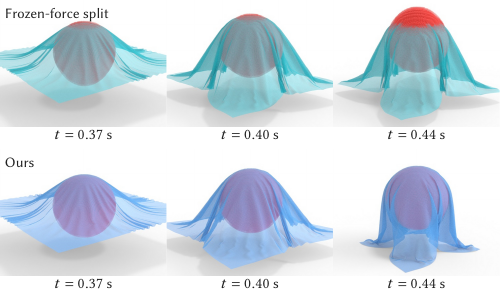}
    \caption{\textbf{Comparison with the frozen-force split.}~~A 1\,kg cloth falls onto a 24\,kg elastic ball that rebounds from the floor. With the split (top), the ball pushes through the cloth. With our coupling (bottom), it stays under the cloth.}\label{fig:ball}
    \Description{}
\end{figure}

\begin{figure}
    \centering
    \includegraphics[width=\linewidth]{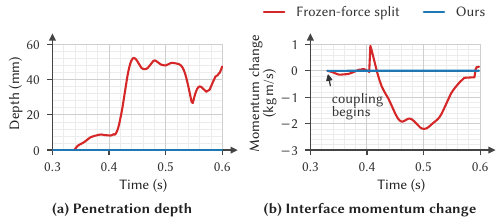}
    \caption{\textbf{Penetration and momentum in \autoref{fig:ball}.}~~(a) The depth of the ball's deepest particle past the cloth. (b) The vertical momentum created at the interface, i.e., the change in the total momentum of the cloth and the ball less the impulses of their weight and of the floor. A coupling that conserves momentum keeps it at zero.}\label{fig:ball_plots}
    \Description{}
\end{figure}

\paragraph{Frozen-force split}
The bound of Eq.~\eqref{eq:bound} predicts that the split of Li et al.~\shortcite{li2024dynamicduo} cannot stop an impact in which the MPM system carries large momentum, so that its particles cross the contact band within one step. To test this, we implemented the split on the same garment solver, contact and ball, so that only the coupling differs. As in their method, the contact force of the garment step is frozen and drives explicit MPM substeps with Coulomb friction on the grid. In \autoref{fig:ball}, a 1\,kg cloth falls onto a 24\,kg elastic ball that rebounds from the floor, so the two meet at about 4.5\,m/s. At a time step size of $h=2$\,ms, the particles then approach the cloth by about 9\,mm per step, more than the 3.5\,mm of the contact band, and with the split the ball pushes through the cloth. By 0.5\,s, about 15k of its 195k particles lie on the far side, up to 52\,mm past the cloth (\autoref{fig:ball_plots}a). With our coupling, no particle crosses the cloth.

The split also creates momentum at the interface. Only gravity, the floor and the interface act on the cloth and the ball, so once the impulses of their weight and of the floor are removed, any change in their total momentum is momentum that the interface creates. With the split, it gains and loses up to 2\,kg\,m/s once the ball passes the cloth (\autoref{fig:ball_plots}b), and it does so with or without the friction on the grid. With our coupling, it stays within a variation of 0.003\,kg\,m/s. Both failures follow from freezing the contact force over the substeps. They make the split hard to use for chamber-filled garments, where the filler presses on the fabric from inside and the interface exchanges large momentum whenever the garment is dropped, folded or pressed. The split is better suited to materials that flow along a surface or pile up on it, such as the water, sand, honey and snow shown by Li et al.~\shortcite{li2024dynamicduo}.

\begin{figure}
    \centering
    \includegraphics[width=\linewidth]{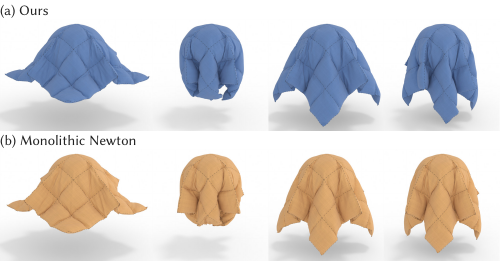}
    \caption{\textbf{Ours and the monolithic Newton solve.}~~The quilt with $6\times6$ chambers falls onto a ball, solved by (a) ours and (b) the monolithic Newton solve. From left to right, the quilt lands on the ball, wraps around it, swings, and keeps swinging after 5\,s.}\label{fig:newton_renders}
    \Description{}
\end{figure}

\paragraph{Monolithic Newton}
The split fails because the force on the garment is frozen within the step. As mentioned in \autoref{sec:bg_coupled}, a coupling that keeps both systems implicit without any split solves the coupled step of Eq.~\eqref{eq:coupledcon} by Newton's method on one merged system over the garment vertices and the grid nodes. In this paragraph, we compare our method with this monolithic Newton solve, under the same contact, the same filler and the same stopping rule, i.e., every iterative solve stops once the RMS change of the displacement between two iterations falls below $\epsilon_x=0.15$\,\textmu m per step. We leave the complete implementation and the algorithm of the monolithic Newton solve to \autoref{app:newton}. A quilt of $1.2\times1.2$\,m with $6\times6$ chambers of soft fabric (42.4K vertices, \autoref{tab:perf}) falls onto a ball of radius 0.2\,m, at a time step of 0.5\,ms. \autoref{fig:newton_renders} shows the drop over five seconds. In both methods, the quilt lands on the ball, wraps around it and keeps swinging on it.

\begin{figure}
    \centering
    \includegraphics[width=\linewidth]{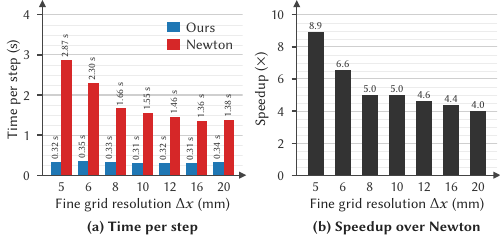}
    \caption{\textbf{Cost against the size of the filler grid.}~~(a) Time per step of ours and of the monolithic Newton solve, and (b) the speedup of ours, for each fine grid resolution $\Delta x$ of the filler in \autoref{tab:newton_scaling}.}\label{fig:newton_scaling}
    \Description{}
\end{figure}

\autoref{tab:newton_scaling} and \autoref{fig:newton_scaling} compare the cost per step as we refine the grid of the filler from 20 to 5\,mm. The time per step of ours stays between 310 and 351\,ms, while that of the monolithic Newton grows from 1.4 to 2.9\,s. Ours is therefore 4.0$\times$ faster on the coarsest grid and 8.9$\times$ faster on the finest.

\begin{table}
  \caption{\textbf{Cost per step against the size of the filler grid.}~~The quilt of \autoref{fig:newton_conv} (42.4K garment vertices) falls onto the ball at a time step of 0.5\,ms, with the grid spacing $\Delta x$ of the filler between 20 and 5\,mm. The statistics are averaged over the sequence. For ours, we list the wall time per step, the ADMM sweeps, the Newton iterations (\#NT) and total PCG iterations (\#PCG) of the garment subproblem and the Newton iterations of the filler subproblem. For the monolithic Newton solve, we list the wall time per step, the Newton iterations, the total PCG iterations and the block rows of the merged system, i.e., the garment vertices and the grid nodes. $\Delta x$ is in mm, the time in ms, and the last column is the speedup of ours.}\label{tab:newton_scaling}
  \footnotesize
  \setlength{\tabcolsep}{1.75pt}
  \centering
  \begin{tabular}{rr|rrrrr|rrrr|r}
    \hline
    & & \multicolumn{5}{c|}{Ours} & \multicolumn{4}{c|}{Monolithic Newton} & \\
    \cline{3-11}
    & grid & & & \multicolumn{2}{c}{garment} & filler & & & & & \\
    $\Delta x$ & DOFs & time (ms) & \#sweeps & \#NT & \#PCG & \#NT & time (ms) & \#NT & \#PCG & rows & $\times$\\
    \hline
    20 & 15K & 341 & 13.5 & 16.7 & 2,500 & 15.5 & 1,375 & 3.4 & 1,748 & 57K & 4.0\\
    16 & 24K & 310 & 12.2 & 15.5 & 2,331 & 14.2 & 1,361 & 3.5 & 1,805 & 66K & 4.4\\
    12 & 46K & 315 & 12.4 & 15.7 & 2,259 & 14.4 & 1,459 & 3.6 & 1,928 & 87K & 4.6\\
    10 & 69K & 312 & 12.1 & 15.3 & 2,213 & 14.1 & 1,553 & 3.6 & 1,976 & 110K & 5.0\\
    8 & 113K & 332 & 12.5 & 15.6 & 2,226 & 14.5 & 1,664 & 3.4 & 1,936 & 152K & 5.0\\
    6 & 218K & 351 & 11.9 & 15.0 & 2,093 & 13.9 & 2,301 & 4.2 & 2,241 & 253K & 6.6\\
    5 & 333K & 322 & 9.7 & 12.9 & 1,809 & 11.7 & 2,868 & 4.1 & 2,356 & 364K & 8.9\\
    \hline
  \end{tabular}
\end{table}

\begin{figure}
    \centering
    \includegraphics[width=\linewidth]{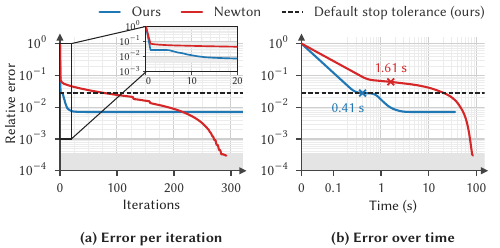}
    \caption{\textbf{Convergence of one step.}~~One step of a quilt with $6\times6$ chambers falling onto the ball, on a fine grid of $\Delta x=8$\,mm, solved by ours and by the monolithic Newton solve. We set the tolerances about three orders of magnitude tighter than in our simulations to complete the curves. The error is measured on the displacement of the quilt, relative to its value at the start of the step. (a) Error per iteration, i.e., per sweep for ours and per Newton iteration for the monolithic Newton solve, with the first 20 iterations enlarged. (b) Error over time. The dashed line marks where our method meets the stopping rule $\epsilon_x=0.15$\,\textmu m per step on a quilt of $1.2\times1.2\,\text{m}$ and stops, at 0.41\,s, while the monolithic Newton solve stops at 1.61\,s. We mark both exit points with crosses. Note that the stopping rule measures the norm of the change in displacement between iterations, so the two methods do not exit at the same relative error.}\label{fig:newton_conv}
    \Description{}
\end{figure}

\begin{figure}[t]
    \centering
    \includegraphics[width=\linewidth]{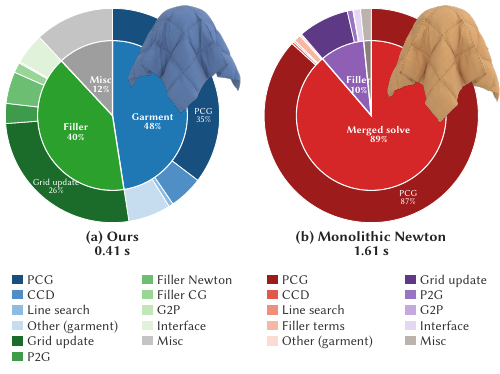}
    \caption{\textbf{Time of the step in \autoref{fig:newton_conv}.}~~The insets show the quilt of \autoref{fig:newton_renders} after 1.8\,s. The inner ring splits the step into the garment subproblems (ours) or the merged solve (monolithic Newton), the filler and the rest (Misc), i.e., buffer copies, memory resets and other setup. The outer ring splits them further.}\label{fig:newton_pies}
    \Description{}
\end{figure}

To see how the two methods converge within one step, we solve one step of the drop with every tolerance three orders of magnitude tighter than in our simulations (\autoref{fig:newton_conv}). Ours reaches a relative error of 1\,\% within 1.6\,s, while the monolithic Newton needs 50\,s. For a stricter convergence condition, however, the monolithic Newton reaches a relative error of $10^{-4}$ after 84\,s, while ours hardly reaches this accuracy within the time we observed. The monolithic Newton converges slowly in its first part because many contacts at the interface are active at once and clamp its step size. In most of its first 128 iterations, each step moves the quilt by only about 1\,\% of its remaining distance, which is far from the quadratic convergence of Newton's method. Once these contacts are resolved, its steps lengthen, and it converges fast in the last part, as expected. At the default stopping rule, ours takes 0.41\,s for this step and the monolithic Newton 1.61\,s (\autoref{fig:newton_pies}).

\setcounter{topnumber}{1}%

\paragraph{Scalability}
\autoref{tab:newton_scaling} and \autoref{fig:newton_pies} also show how the two methods scale. Ours is insensitive to the size of the MPM system. As the grid DOFs grow from 15K to 333K, our time per step stays nearly constant, since the filler subproblem is solved on its own. In the step of \autoref{fig:newton_pies}, about two thirds of its time goes to the refinement of the adaptive grid, which takes about the same time in the MPM system of both methods. The monolithic Newton instead merges the two systems into one linear system, whose rows grow with the grid from 57K to 364K. Its PCG on this system already takes 87\,\% of the step, and its time per step doubles over the same range. On the other hand, the garment subproblem is the largest part of our step, i.e., 48\,\% of it, mostly in PCG. When the contact at the interface grows or the garment resolution increases, the garment subproblem therefore becomes the bottleneck of our method.

\begin{figure*}
    \centering
    \includegraphics[width=\textwidth]{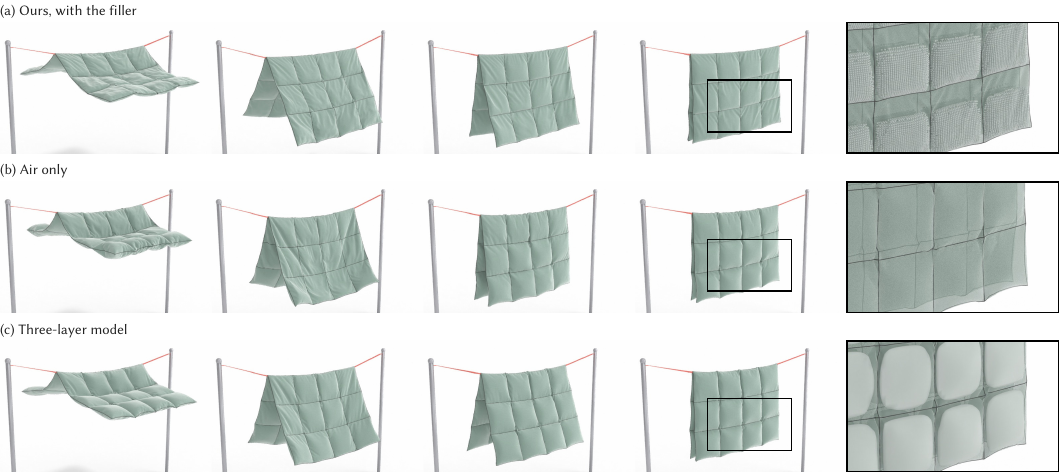}
    \caption{\textbf{Comparison with the air model and the three-layer model.}~~A quilt filled for a target pressure of 10\,Pa is released over a clothesline, (a) with our filler, (b) with air only, i.e., the target pressure kept in its chambers at equal weight, and (c) with the three-layer model of Chen et al.~\shortcite{chen2013friction}. In the right column, we highlight the filler or the inner bodies, with the quilt kept half transparent. With air only, the chambers inflate like balloons. With our filler and no friction between the garment and the filler, the filling sags to the bottom of every chamber and the fabric wrinkles. With the three-layer model, the quilt settles almost like the air model, with the inner bodies spread over the chambers.}\label{fig:line}
    \Description{}
\end{figure*}

\autoref{tab:newton_scaling} also shows that the speedup of ours decreases as the MPM system shrinks, from 8.9$\times$ on the finest grid to 4.0$\times$ on the coarsest. This is expected. Ours needs the ADMM sweeps to reach the momentum balance at the interface, while the monolithic Newton reaches it in one solve. When the MPM system is small, the interface weighs more in the coupled problem. From the finest to the coarsest grid, the grid DOFs shrink from 333K to 15K, while the interface keeps between 28K and 34K particles. The filler then adds only a small internal force of its own, and the coupled problem is close to a pure contact between the garment and the particles, which one merged solve handles more efficiently.

\paragraph{Air model and three-layer model}
To model chambers that look plump, such as those of a quilt, there are several other options. One of the simplest fills every chamber with air at a constant pressure, as for inflatables~\cite{skouras2014inflatables}. In addition, Chen et al.~\shortcite{chen2013friction} model a filled object with three layers, i.e., a cloth cover, an airtight inner body simulated by corotational finite elements, and an air layer between the two. The air layer stores an amount of air at every cloth vertex, whose pressure follows from the ideal gas law and the volume between the vertex and the inner body. The air leaks through the cloth by Darcy's law and flows along the layer, and its pressure pushes the cloth and the inner body apart. In each step, the cloth and the inner body are first simulated separately, then their collisions and friction are resolved, and finally the air is updated by one implicit solve and its pressure is applied to both.

We compare our method with these two models, both implemented on our garment solver and contact. We lay a $1.2\times1.8\,\text{m}$ quilt with $4\times6$ chambers over a clothesline whose ends are fixed, and release it under gravity (\autoref{fig:line}). All quilts start from the same rest state, which our inverse problem fills for a target pressure of 10\,Pa, and weigh the same. For the air model, every chamber keeps the target pressure, and the weight of the filler is added to the fabric. For the three-layer model, every chamber holds a thin inner body with the weight of the filler, tied to the seams of its chamber so that it stays inside, and the layer keeps the target pressure. With air only, the chambers first balloon right after the release, and the quilt then bounces like an air cushion. In the three-layer model, the inner bodies add a volume of their own to every chamber. While the quilt folds over the line, its chambers stay evenly plump and its two halves hang as stiff panels (second column of \autoref{fig:line}). Since the pressure in the layer still holds the chambers open, the quilt then settles almost like the air model. With our filler and no friction between the garment and the filler, the filling sags to the bottom of every chamber, the fabric wrinkles, and the quilt soon comes to rest. Our model therefore suits quilts, whose filling has weight and moves inside the chambers. The filling supports the volume of every chamber inelastically, i.e., it absorbs the motion instead of springing back, while the fabric over it moves freely. The air model and the three-layer model instead suit air cushions, whose shape is held by the pressure.

\subsection{More results}\label{sec:results_more}
We demonstrate our method with more results, which show that it couples with various boundary conditions and finite element systems. The statistics and the resolutions of all scenes are listed in \autoref{tab:perf} and \autoref{tab:stats}. Please see the supplemental video for the animations.

\begin{figure*}
    \centering
    \includegraphics[width=\textwidth]{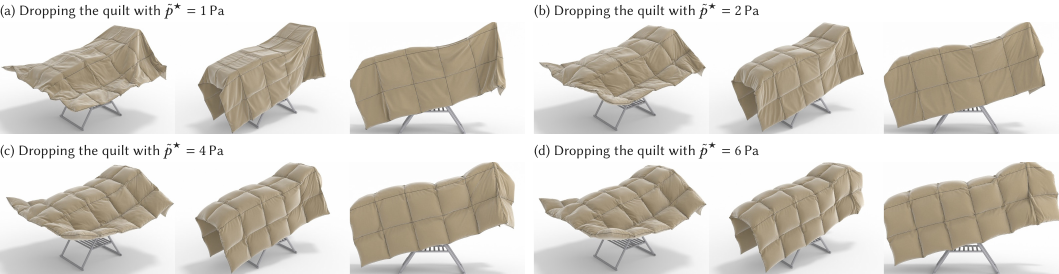}
    \caption{\textbf{Drop onto a drying rack.}~~We fill the four quilts of \autoref{fig:init_targets} by the inverse problem and drop each onto a drying rack, with the target pressure rising from 1\,Pa in (a) to 6\,Pa in (d). At 1\,Pa, the quilt wraps the rack loosely and folds at its corners. At higher target pressures, the chambers stay round after the impact, and the quilt bridges the rack as a thick shell whose sides hang in wider curves.}\label{fig:rack}
    \Description{}
\end{figure*}

\paragraph{Drop onto a drying rack}\label{sec:results_rack}
We fill the four quilts of \autoref{fig:init_targets} by the inverse problem and drop each onto a drying rack (\autoref{fig:rack}). The target pressure sets how the quilt drapes. At 1\,Pa, the quilt is nearly flat, wraps the rack loosely and folds at its corners. As the target pressure rises, the chambers stay round after the impact, and the quilt bridges the rack as a thick shell whose sides hang in wider curves. Note that how plump a quilt looks, and how much its chambers hold, is decided jointly by the target pressure, the stiffness of the membrane, which sets how far the fabric stretches under the pressure, and the weight of the filler, which sets how fast the hydrostatic target pressure of Eq.~\eqref{eq:hydro} falls with height. The clothesline quilt in \autoref{fig:line} has a filler about seven times denser than these quilts, which is why it looks thinner even at a higher target pressure of 10\,Pa.

\begin{figure*}
    \centering
    \includegraphics[width=\textwidth]{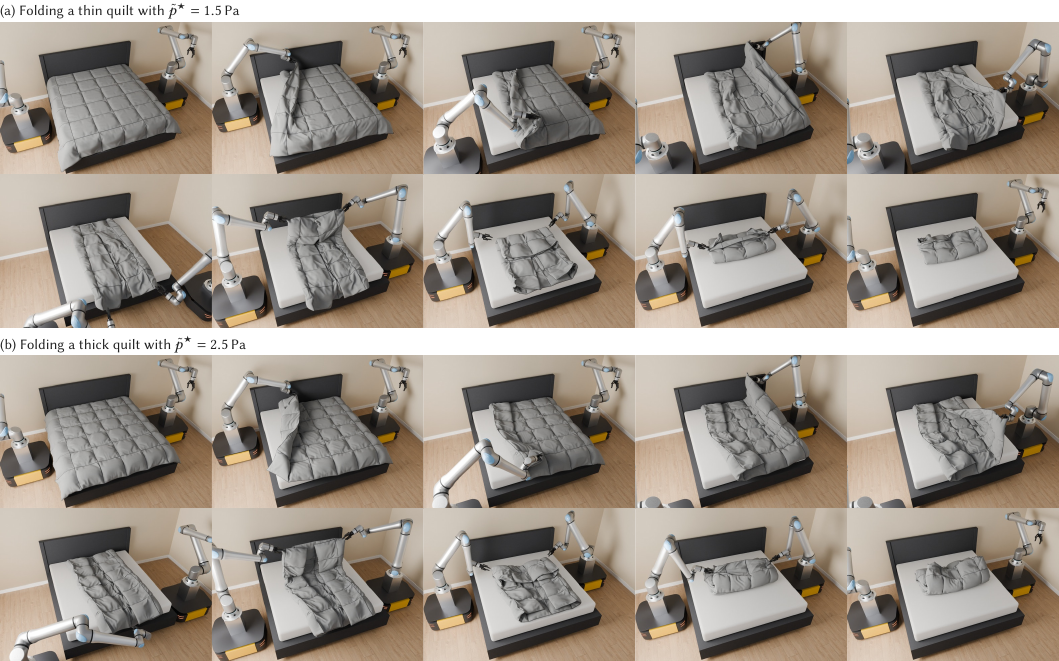}
    \caption{\textbf{Folding a quilt.}~~Two robot arms on wheeled bases fold (a) a thin quilt filled to 1.5\,Pa and (b) a thick quilt filled to 2.5\,Pa on a bed. Each gripper lifts the hem, carries it along an arc and lets go at the landing. Each quilt takes two rows. From left to right and top to bottom, the settled quilt, the head and the foot corner of the left side and then of the right side carried to the middle one at a time, the folded sides, the head end lifted by both arms and laid down, the foot end folded over, and the final stack. The thick quilt resists the folds, so its flaps lie less flat and its final stack is thicker.}\label{fig:fold}
    \Description{}
\end{figure*}

\paragraph{Folding a quilt}\label{sec:results_fold}
Our coupling also handles garments that are manipulated. In \autoref{fig:fold}, two robot arms on wheeled bases fold a king-size quilt that has settled on a bed. The grippers are moving boundaries of the garment system, and they interact with the garment through sticky frictional contact. Once the pads close, the fabric between them follows the gripper until the release. The arms fold the left and the right side to the middle, then the head and the foot end. We run the same motions on two quilts, filled to target pressures of 1.5 and 2.5\,Pa. The thinner quilt folds flat into a low stack. The plumper quilt resists the folds with its full chambers, so the flaps lie less flat and the final stack is thicker.

\begin{figure*}
    \centering
    \includegraphics[width=\textwidth]{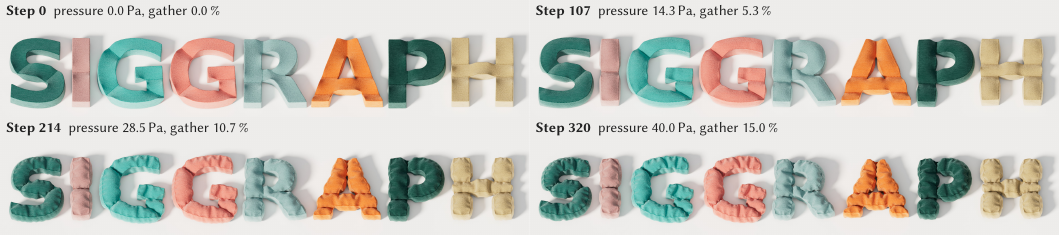}\par\nointerlineskip
    \includegraphics[width=\textwidth]{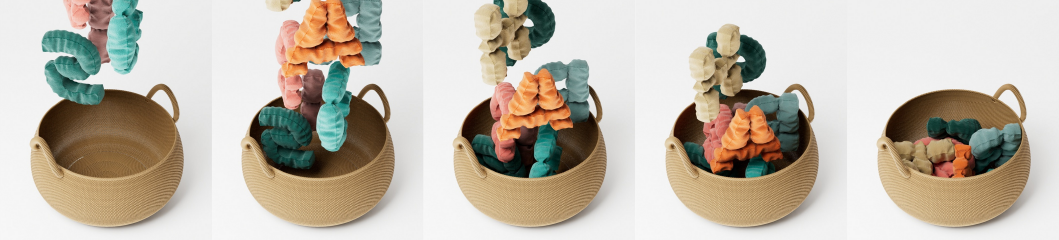}
    \caption{\textbf{Making SIGGRAPH pillows.}~~Top, the forward problem of the eight SIGGRAPH letters. Each letter starts from its cover settled under gravity, and the target pressure and the gather ramp up together until the pillow reaches its target shape. The step and the values of each image are given above it. Bottom, the eight letters, filled by the inverse problem, are released in a stack over a woven basket and fall into it one after another. The basket is simulated together with the letters as a finite element shell.}\label{fig:pillows}
    \Description{}
\end{figure*}

\paragraph{Making the ``SIGGRAPH'' pillows}\label{sec:results_scenes}
The eight SIGGRAPH letters are baffle-box pillows, each initialized from its pattern (\autoref{fig:pillows}, top). The forward problem first lets the empty cover settle under gravity at zero pressure. It then ramps the target pressure to 40\,Pa and the gather to 15 percent, so the panels between the seams plump up and the fabric puckers along the seams. After the inverse problem, we drop the filled letters into a woven basket (\autoref{fig:pillows}, bottom). The basket is a stiff shell simulated with finite elements in our system, and our method couples it robustly with the letters without special treatment. After the release, the letter pillows land one after another and stack up at different heights.

\begin{figure*}
    \centering
    \includegraphics[width=\textwidth]{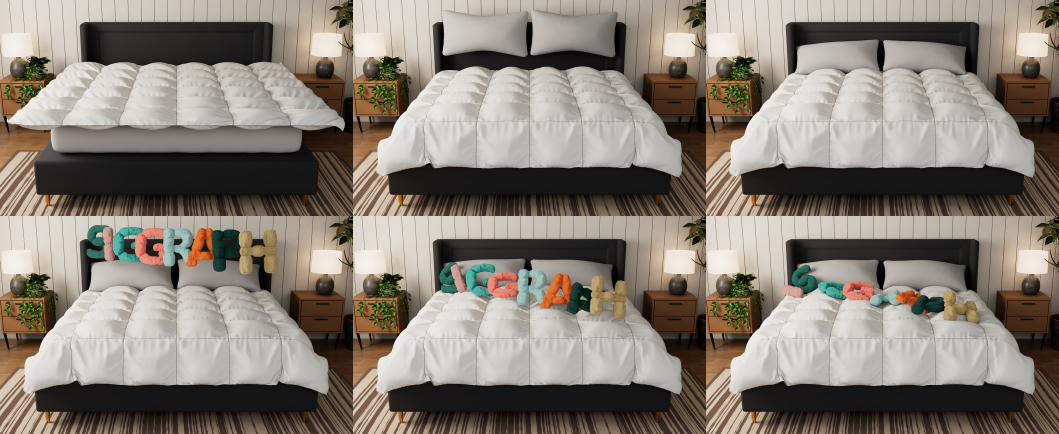}
    \caption{\textbf{A dressed bed.}~~A king-size quilt, two pillows and the eight letter pillows, all initialized from their patterns, are dropped in turn onto a soft mattress and simulated on one filler grid. The bed frame is a static boundary, while the mattress is simulated as a deformable solid of finite elements, and our method couples the garments and their filler with it robustly.}\label{fig:scenes}
    \Description{}
\end{figure*}

\paragraph{Dressing a bedroom}\label{sec:results_bed}
We provide more details on the scene of the teaser (\autoref{fig:teaser}), whose sequence is shown in \autoref{fig:scenes}. A king-size quilt of $6\times6$ chambers, two pillows and the eight letter pillows, with 201.7k garment vertices and 498.4k particles in total, are dropped in turn onto a soft mattress. The quilt is released just over the mattress and settles over its sides. Then the pillows fall from above the headboard and come to rest against it, and the letters fall in a row onto the quilt, where they bounce and tumble before they settle. All garments share one filler grid, although the quilt holds a soft filler and the pillows and the letters a stiffer one. The bed frame is a static boundary, and the mattress is a deformable solid of finite elements, which our coupling handles like any other body.

\begin{figure*}
    \centering
    \includegraphics[width=\textwidth]{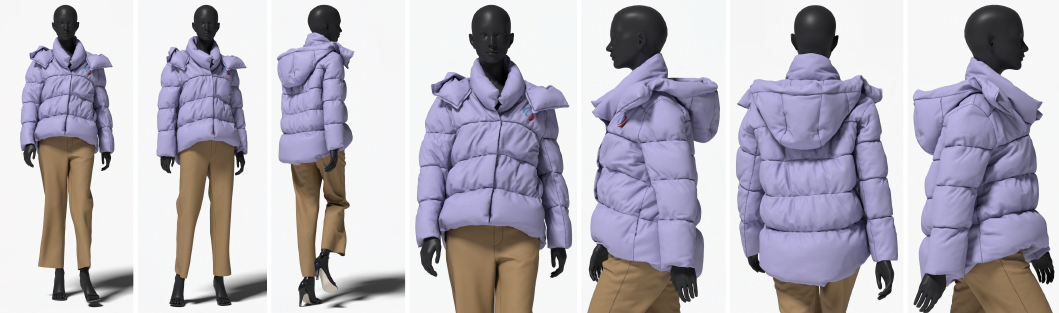}
    \caption{\textbf{The short down coat on a walking character.}~~The coat of \autoref{fig:coat_init}, filled by the inverse problem at a target of 10\,Pa, on a character walking a fashion show. From left to right, the character walks towards the camera, arrives and turns away, then a stride seen from the front and from the right, and on the way back from behind and from the left. The chambers stay plump through the walk, and the hood and the hem swing with the stride and the turn.}\label{fig:coat_a}
    \Description{}
\end{figure*}

\begin{figure*}
    \centering
    \includegraphics[width=\textwidth]{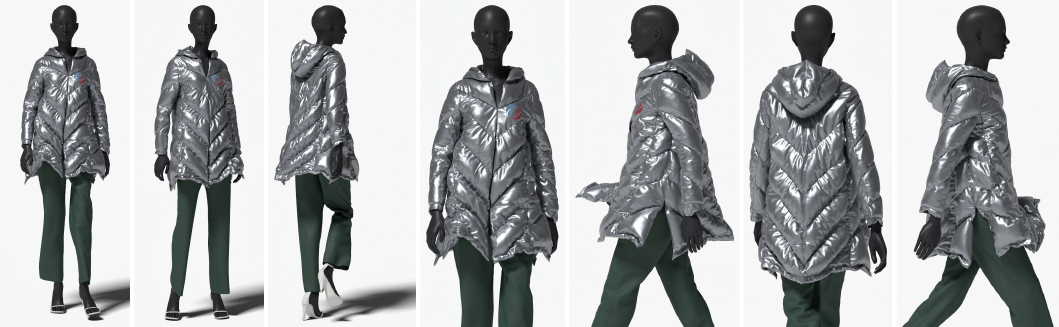}
    \caption{\textbf{The long down coat on a walking character.}~~A coat of 80 chambers sewn through along diagonal seams, filled at 5\,Pa, on the same walk and in the same views as \autoref{fig:coat_a}. The hem flares with every stride and at the turn and falls back as the character walks on, and the diagonal chambers keep their rounded profile under the arms and at the hem.}\label{fig:coat_b}
    \Description{}
\end{figure*}

\paragraph{Down coats at a fashion show}\label{sec:results_coats}
We dress a character with two down coats and let it walk a fashion show (\autoref{fig:coat_a} and \autoref{fig:coat_b}). Each coat is built from its sewing pattern, as \autoref{app:pattern} describes, and initialized by the method of \autoref{sec:init}. The short down coat is the puffer of \autoref{fig:coat_init} with a hood and a collar, and the long down coat is sewn through along diagonal seams. In both shows, the coat swings with the stride, and the hood and the hem lag behind the turn before they settle again. The chambers stay plump where the coat folds under the arms and at the hem, and the diagonal chambers of the long coat keep their rounded profile while its hem flares.

%% file: conclusion.tex
\section{Conclusion}\label{sec:conclusion}
We have presented a framework for realistic composite fabrics, i.e., shells of fabric sewn into chambers that hold a loose filler. A consensus ADMM couples an implicit shell solver with augmented Lagrangian contact and an implicit MPM, so that the whole filler acts on the fabric within one time step and the momentum exchanged at the interface balances exactly. A sag-free initialization turns a sewing pattern and a target pressure into a garment in static equilibrium, and a fiber filler model gives the filler its compaction, hysteresis and slow re-loft. Together, they let quilts, pillows, down coats and a dressed bed start from their sewing patterns, keep their shape at rest and respond to loads with the weight and the stiffness of their filling.

\paragraph{Limitations and future work}
First, our method is far from real time. With time steps of 0.5 to 1\,ms, a step takes from about 80\,ms to a few seconds (\autoref{tab:stats}), which rules out games and interactive garment design. The garment subproblem takes the largest part of a step (\autoref{fig:newton_pies}), so a faster contact solve for the fabric would help most.

Second, we do not model air in the coupling at the interface. In a real comforter, the trapped air flows through the filler faster than it leaves through the fabric, so pressing one chamber inflates its neighbors. Modeling the pore pressure on the grid of the filler, with the fabric as a permeable boundary, would capture this effect.

Our method can also serve as a general strong coupling of finite elements and MPM. Since every particle enters the contact as a thick point on one side of the fabric, a liquid that soaks through a garment requires further exploration.

%% file: appendix.tex
\appendix
\section{Monolithic Newton Solve of the Coupled Step}\label{app:newton}
To measure what our split costs and whether it changes the result (\autoref{sec:results_compare}), we also solve the coupled step of Eq.~\eqref{eq:coupledcon} by Newton's method on one system over the garment vertices and the grid nodes. This solver keeps the contact model of \autoref{sec:bg_al}, the filler of \autoref{sec:bg_mpm}, the interface set $\mathcal{I}$ of Eq.~\eqref{eq:band} and the verification of the particles outside it. It differs from our coupling only in that the interface particles have no copies, so their positions are those of the grid. \autoref{alg:newton} summarizes one time step.

\paragraph{Unloading}
The step starts as an MPM Lite step. The particles unload to the cell centers with the weights $w_{cp}$, and the cells to their corner nodes with $w_{ic}=1/8$. With the mass $m_p$, the velocity $\vec{v}_p$ and the affine matrix $\mat{C}_p$ of APIC~\cite{jiang2015apic} of each particle,
\begin{equation}\label{eq:app_p2c}
  \begin{gathered}
  m_c = \textstyle\sum_p w_{cp}\, m_p, \qquad m_c\vec{v}_c = \textstyle\sum_p w_{cp}\, m_p\big(\vec{v}_p + \mat{C}_p(\vec{x}_c-\vec{x}^n_p)\big), \\
  m_i = \textstyle\sum_c w_{ic}\, m_c, \qquad m_i\vec{v}^n_i = \textstyle\sum_c w_{ic}\, m_c\big(\vec{v}_c + \mat{C}_c(\vec{x}_i-\vec{x}_c)\big).
  \end{gathered}
\end{equation}
Here, $\vec{x}_c$ and $\vec{x}_i$ are the positions of cell center $c$ and node $i$, and $\mat{C}_c$ is the mass-weighted average of $\mat{C}_p$. The cells also receive $V_c$ and $\bm{\tau}_c$ by Eq.~\eqref{eq:unload} and recover $\mat{S}_c$ by Eq.~\eqref{eq:fillerinv}. Then $\mat{M}_g=\operatorname{diag}(m_i)$, and $\vec{v}^*_i$ is $\vec{v}^n_i$ accelerated by gravity over the step. On the adaptive grid, a hanging node is not an unknown, and its share passes to the coarse nodes that constrain it (\autoref{sec:implementation}). From here on, the solve needs only the cells and the nodes, which stay fixed during the step, and no particle is visited again except the interface particles.

\paragraph{Unknowns}
To put the garment position $\vec{x}$ and the grid velocity $\vec{v}$ in one system, we replace $\vec{v}$ by the grid displacement $\vec{d}=h\vec{v}$, so that both unknowns are in meters. With $\mat{W}=\mat{P}/h$, an interface particle ends the step at
\begin{equation}\label{eq:app_xp}
  \vec{x}_p(\vec{d}) = \vec{x}^n_p + (\mat{W}\vec{d})_p = \vec{x}^n_p + \textstyle\sum_i w_{ip}\,\vec{d}_i, \qquad p\in\mathcal{I},
\end{equation}
with $w_{ip}=\sum_c w_{cp}\,w_{ic}$. Intuitively, $\mat{W}$ is the grid-to-particle transfer applied to a displacement, and $\mat{W}^\top$ is the particle-to-grid transfer that carries the contact force on a particle to the nodes. These two products are the only transfers inside the solve.

\begin{algorithm}[t]
  \caption{One time step of the monolithic Newton solve}\label{alg:newton}
  \small
  \KwIn{garment $\vec{x}^t,\vec{v}^t$, particles, active set $\mathcal{C}$ with multipliers $\lambda_i$}
  \KwOut{garment $\vec{x}^{t+1},\vec{v}^{t+1}$, particles $\vec{x}^{n+1}_p$, updated $\mathcal{C}$}
  build $\mathcal{I}$ (Eq.~\eqref{eq:band}), unload the particles (Eq.~\eqref{eq:app_p2c}), recover $\mat{S}_c$, build $\mat{W}$\;
  $(\vec{x},\vec{d}) \leftarrow (\vec{x}^t,\vec{0})$, \quad $(\hat{\vec{x}},\hat{\vec{d}}) \leftarrow (\vec{x}^t,\, h\vec{v}^*)$\;
  \Repeat{$(\vec{x},\vec{d})$ has caught up with $(\hat{\vec{x}},\hat{\vec{d}})$}{
    linearize every pair of $\mathcal{C}$ at $(\vec{x},\, \vec{x}^n+\mat{W}\vec{d})$ \tcp*{Eq.~\eqref{eq:lincon}}
    \Repeat{the RMS increment of $(\hat{\vec{x}},\hat{\vec{d}})$ is below $\epsilon_x$}{
      evaluate $\mat{F}_c(\hat{\vec{d}})$ per cell and the garment terms at $(\hat{\vec{x}},\, \vec{x}^n+\mat{W}\hat{\vec{d}})$\;
      solve Eq.~\eqref{eq:app_newton} for $(\delta\vec{x},\delta\vec{d})$ by PCG\;
      $(\hat{\vec{x}},\hat{\vec{d}}) \mathrel{+}= \beta\,(\delta\vec{x},\delta\vec{d})$, $\beta$ by line search on Eq.~\eqref{eq:app_lagrangian}\;
    }
    $\lambda_i \leftarrow \max(0,\, \lambda_i-\kappa\, c_i(\hat{\vec{x}},\hat{\vec{d}}))$ for $i\in\mathcal{C}$\;
    $\alpha \leftarrow$ CCD from $(\vec{x},\vec{d})$ to $(\hat{\vec{x}},\hat{\vec{d}})$, add the blocking pairs to $\mathcal{C}$\;
    $(\vec{x},\vec{d}) \leftarrow (1-\alpha)(\vec{x},\vec{d}) + \alpha(\hat{\vec{x}},\hat{\vec{d}})$\;
  }
  $\vec{x}^{t+1}\leftarrow\vec{x}$, \quad $\vec{v}^{t+1}\leftarrow(\vec{x}-\vec{x}^t)/h$, \quad $\vec{v}\leftarrow\vec{d}/h$\;
  load the particles (Eq.~\eqref{eq:app_load}), advect them, update $\mat{F}_p$ (Eq.~\eqref{eq:Fupdate})\;
  \lIf{$d_q(\vec{x}) < \bar{r}$ for some $q\notin\mathcal{I}$}{increase $\eta$ and restart the step}
\end{algorithm}

\paragraph{Filler energy}
In the new unknown, the filler term of Eq.~\eqref{eq:coupledcon} reads
\begin{equation}\label{eq:app_EB}
  \begin{gathered}
  E_B(\vec{d}/h) = \tfrac12\,\norm{\vec{d}-h\vec{v}^*}^2_{\mat{M}_g} + h^2\textstyle\sum_c V_c\,\Psi\big(\mat{F}_c(\vec{d})\big), \\
  \mat{F}_c(\vec{d}) = \Big(\mat{I} + \textstyle\sum_{i} \vec{d}_i\,\nabla w_{ic}^\top\Big)\,\mat{S}_c ,
  \end{gathered}
\end{equation}
where $\nabla w_{ic}$ is the gradient of the trilinear shape function of node $i$ at the center of cell $c$, i.e., Eq.~\eqref{eq:trial} with $h\mat{G}_c=\sum_i\vec{d}_i\nabla w_{ic}^\top$. As in an MPM Lite step, the return mapping $\mathcal{Z}$ is applied to $\mat{F}_c$ at every evaluation. The gradient and the Hessian product at node $i$ are
\begin{equation}\label{eq:app_gradB}
  \begin{gathered}
  \nabla_{\vec{d}_i} E_B = m_i\,(\vec{d}_i - h\vec{v}^*_i) + h^2\textstyle\sum_{c\ni i} V_c\,\mat{P}(\mat{F}_c)\,\mat{S}_c^\top\,\nabla w_{ic}, \\
  (\mat{H}_B\,\delta\vec{d})_i = m_i\,\delta\vec{d}_i + h^2\textstyle\sum_{c\ni i} V_c\Big(\frac{\partial\mat{P}}{\partial\mat{F}} : \delta\mat{F}_c\Big)\,\mat{S}_c^\top\,\nabla w_{ic},
  \end{gathered}
\end{equation}
with $\mat{P}=\partial\Psi/\partial\mat{F}$ and $\delta\mat{F}_c = \sum_j \delta\vec{d}_j\,\nabla w_{jc}^\top\,\mat{S}_c$. Intuitively, the first term is the inertia of the node, and the second gathers the stress of its eight cells like the nodal force of a hexahedral element with one quadrature point. We evaluate $\partial\mat{P}/\partial\mat{F}$ in the principal stretches of $\mat{F}_c$ and project it to be positive semidefinite in every cell, so $\mat{H}_B\succeq\mat{M}_g$. We never store $\mat{H}_B$. A product forms $\delta\mat{F}_c$ from the eight corners of each cell, applies the tangent of the cell and scatters the result back to the corners.

\paragraph{Merged augmented Lagrangian}
Each pair of $\mathcal{C}$ is either a pair of the garment or a point--triangle pair between an interface particle of thickness $r$ and a garment triangle. Since $\vec{x}_p$ is linear in $\vec{d}$, the linearized constraint $c_i(\hat{\vec{x}},\hat{\vec{d}})$ of Eq.~\eqref{eq:lincon} is linear in both unknowns, and the intermediate state minimizes
\begin{equation}\label{eq:app_lagrangian}
  \mathcal{L}(\hat{\vec{x}},\hat{\vec{d}}) = E_A(\hat{\vec{x}}) + E_B(\hat{\vec{d}}/h) + \sum_{i\in\mathcal{C}} \tfrac{\kappa}{2}\big(\max(0,\, \lambda_i/\kappa - c_i(\hat{\vec{x}},\hat{\vec{d}}))\big)^2
\end{equation}
with the lagged friction of \autoref{sec:bg_al}. In other words, this is Eq.~\eqref{eq:phr} with the interface particles as massless points moved by the grid. The outer loop of \autoref{sec:bg_al} runs on $(\vec{x},\vec{d})$ unchanged, i.e., the multipliers are updated after each minimization and the intersection-free state advances toward the intermediate state as far as CCD allows. Since the particles move linearly with $\vec{d}$, they follow straight paths in $\alpha$ like the garment vertices, so the same CCD certifies their paths.

\paragraph{Newton step}
Let $(\vec{g}_x,\vec{g}_z)$ and $\mat{A}_{xx}$, $\mat{A}_{xz}$, $\mat{A}_{zz}$ be the gradient and Hessian blocks of all terms of Eq.~\eqref{eq:app_lagrangian} but the filler, taken with respect to the garment vertices and the particle positions $\vec{z}=\vec{x}^n+\mat{W}\vec{d}$. They are what the garment solver assembles with the particles as massless points, so $\vec{g}_z$ and $\mat{A}_{zz}$ hold only contact and friction. By the chain rule through Eq.~\eqref{eq:app_xp}, one Newton step solves
\begin{equation}\label{eq:app_newton}
  \begin{bmatrix} \mat{A}_{xx} & \mat{A}_{xz}\mat{W} \\ \mat{W}^\top\mat{A}_{zx} & \mat{H}_B + \mat{W}^\top\mat{A}_{zz}\mat{W} \end{bmatrix}
  \begin{bmatrix} \delta\vec{x} \\ \delta\vec{d} \end{bmatrix}
  = -\begin{bmatrix} \vec{g}_x \\ \nabla_{\vec{d}}E_B + \mat{W}^\top\vec{g}_z \end{bmatrix}.
\end{equation}
Here, the upper row is the garment step with the particles moving with the grid, and the lower row is the MPM Lite step of Eq.~\eqref{eq:app_gradB} under the contact force that $\mat{W}^\top$ carries to the nodes. The matrix is symmetric positive definite whenever the garment's is, because $\mat{H}_B\succeq\mat{M}_g$ and $\mat{W}^\top\mat{A}_{zz}\mat{W}\succeq0$. Intuitively, the lower right block couples the grid nodes that share an interface particle through its contact, and the off-diagonal blocks carry the contact forces between the fabric and the filler in both directions within one solve. Since one system holds both reactions, the impulses on the two sides are equal and opposite, and no closing solve like Eq.~\eqref{eq:commit} is needed. A backtracking line search on Eq.~\eqref{eq:app_lagrangian} chooses the step factor $\beta$ and rejects a trial whose $\mat{F}_c$ leaves the admissible range of the filler, like an inverted element. When a cell already sits at the edge of this range and the Newton direction compresses it further, no step factor is admissible. We then treat the range as an inequality constraint with an active set, i.e., we hold the grid nodes of the cells at its edge for the rest of the time step, and the next Newton step solves for the other unknowns. The iterations stop on the same displacement per step as our sweeps.

\begin{figure*}[!t]
    \centering
    \includegraphics[width=\textwidth]{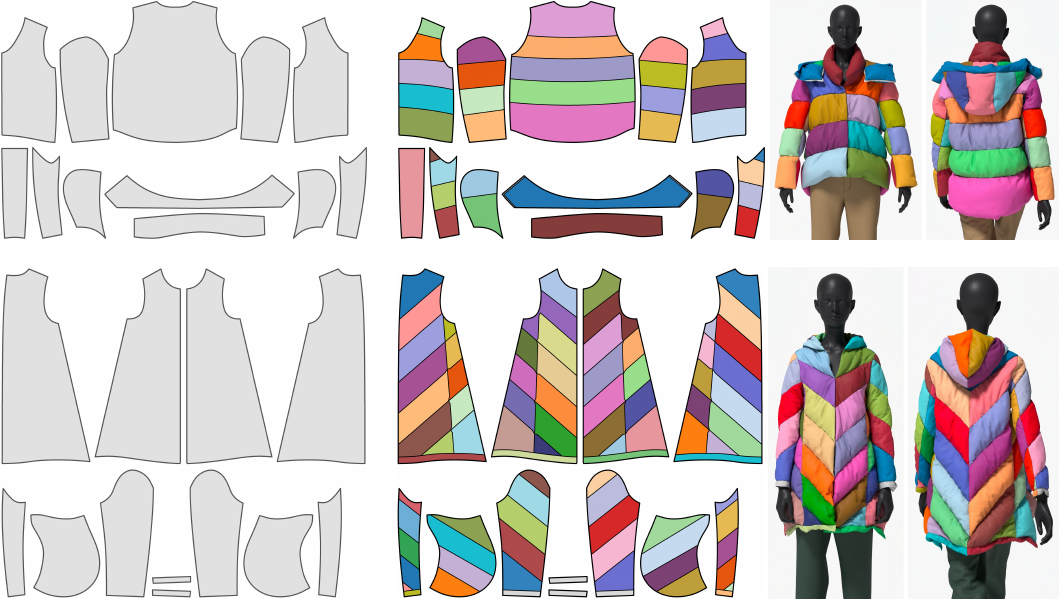}
    \caption{\textbf{Building the down coats from their patterns.}~~The short down coat on the top and the long down coat on the bottom. From left to right, we start from the single-layer sewing pattern of each coat with its seam lines and separate it into chambers along these lines. Each chamber has its own color, and the pieces that stay single-layer are light grey. The two renders on the right show the shell built from the encapsulated chambers on the character, from the front and from behind, with each chamber in the color of its piece.}\label{fig:coat_chambers}
    \Description{}
\end{figure*}

\paragraph{Linear solve}
We solve Eq.~\eqref{eq:app_newton} by preconditioned conjugate gradients without forming the lower right block. A product maps the grid part to the particles by $\mat{W}$, applies the garment operator, gathers the particle rows back by $\mat{W}^\top$ and adds $\mat{H}_B\,\delta\vec{d}$. The preconditioner is block Jacobi, where the block of a grid node is the diagonal block of $\mat{H}_B$ plus $\sum_{p}w_{ip}^2\,\mat{D}_p$, with $\mat{D}_p$ the $3\times3$ contact block of particle $p$. Since the grid block has no stored matrix, the seam-clustered preconditioner of \autoref{sec:implementation} does not apply.

\paragraph{Loading}
The grid velocities $\vec{v}=\vec{d}/h$ load back in the reverse order of the unloading,
\begin{equation}\label{eq:app_load}
  \begin{gathered}
  \vec{v}_c = \textstyle\sum_i w_{ic}\,\vec{v}_i, \qquad \mat{G}_c = \textstyle\sum_i \vec{v}_i\,\nabla w_{ic}^\top, \\
  \bar{\vec{v}}_p = \textstyle\sum_c w_{cp}\,\vec{v}_c, \qquad \nabla\vec{v}_p = \textstyle\sum_c w_{cp}\,\mat{G}_c .
  \end{gathered}
\end{equation}
Each particle advects to $\vec{x}^{n+1}_p = \vec{x}^n_p + h\bar{\vec{v}}_p$, which is Eq.~\eqref{eq:app_xp} at the solved $\vec{d}$, so an interface particle ends exactly where the contact solver placed it. As in MPM Lite~\cite{feng2026mpmlite}, its velocity blends $\bar{\vec{v}}_p$ with the FLIP update, $\mat{C}_p=\nabla\vec{v}_p$, and $\mat{F}_p$ is updated by Eq.~\eqref{eq:Fupdate}. Finally, the particles outside $\mathcal{I}$ are verified against the solved garment.

\section{Building Down Coats from Seam Patterns}\label{app:pattern}
We start from an existing single-layer sewing pattern of the coat, one flat piece per panel with its seam lines (\autoref{fig:coat_chambers}, left). First, we separate the pattern into chambers by cutting every panel along its seam lines, so that each chamber is a closed region of the pattern (middle). Two neighboring chambers share the vertices of their seam line, and the garment seams between panels are sewn vertex to vertex. Then, each chamber is encapsulated by two layers. Its piece of the pattern is the outer layer, and a copy of it placed inward is the inner layer, which bulges inward like a dome that vanishes on the chamber's boundary, where the two layers are sewn together. Its depth is limited by the distance to the body and to the nearby fabric, so that the coat starts in an intersection-free state. Both layers take the flat pattern as their rest shape, so the closed shell of every chamber keeps the shape of the original pattern. The sewn chambers form the two-layer shell of the coat (right), with 38 chambers for the short down coat and 80 for the long one, which the initialization of \autoref{sec:init} fills.